\documentclass[aps,pra,reprint,superscriptaddress]{revtex4-2}
\makeatletter
\let\label\kernel@label
\makeatother

\IfClassLoadedT{article}{
  \usepackage[lmargin=2cm,rmargin=2cm]{geometry}
  \usepackage{subcaption}
  \usepackage{authblk}
  
  \usepackage{algorithm,algpseudocode}
}
\usepackage[utf8]{inputenc}
\usepackage{amsmath,amssymb,amsfonts,mathtools,amsthm,bbm,physics, dsfont}
\usepackage{array}
\usepackage{todonotes}
\usepackage{booktabs}
\usepackage{afterpage}
\usepackage{url}
\usepackage[hidelinks]{hyperref}
\usepackage{comment}
\usepackage{bm}
\usepackage{graphicx}
\usepackage{braket}

\usepackage[OT1]{fontenc}

\usepackage{thmtools}
\usepackage{thm-restate}

\newtheorem{theorem}{Theorem}

\newtheorem{lemma}{Lemma}
\newtheorem{proposition}{Proposition}

\newtheorem{definition}{Definition}
\theoremstyle{definition}

\usepackage{xspace}
\usepackage[capitalise]{cleveref}

\usepackage{xcolor,color}

\newcommand{\diag}{\operatorname{diag}}

\newcommand{\mmd}{$\operatorname{MMD}^2$\xspace}

\newcommand{\Ex}{\mathbb{E}}
\usepackage[normalem]{ulem}
\usepackage{tikz}
\usetikzlibrary{arrows.meta,positioning,calc,fit}
\newcommand{\zm}{\mathbb{Z}^M}
\newcommand{\zmd}{\mathbb{Z}^M_d}

\begin{document}

\title{Efficient classical training of bosonic Born machines beyond binary outputs}

\author{Juan Pablo Rubio P\'erez}
\affiliation{Center for Quantum-Enabled Computing, Center for Theoretical Physics of the Polish Academy of Sciences, Al. Lotnik\'ow 32/46, 02-668 Warsaw, Poland}
\author{Zolt\'an Kolarovszki}
\author{Bence Bak\'o}
\affiliation{HUN-REN Wigner Research Center for Physics, Budapest, Hungary}
\affiliation{E\"otv\"os Lor\'and University, Budapest, Hungary}
\author{Zolt\'an~Zimbor\'as}
\affiliation{HUN-REN Wigner Research Center for Physics, Budapest, Hungary}
\affiliation{University of Helsinki, Yliopistonkatu 4 00100 Helsinki, Finland}
\affiliation{Algorithmiq Ltd, Kanavakatu 3C 00160 Helsinki, Finland}
\author{Micha{\l} Oszmaniec}
\affiliation{Center for Quantum-Enabled Computing, Center for Theoretical Physics of the Polish Academy of Sciences, Al. Lotnik\'ow 32/46, 02-668 Warsaw, Poland}

\begin{abstract}
Born machines are quantum generative models that learn to produce samples resembling a given dataset. Their appeal stems from near-term protocols, such as Boson Sampling and its variants, which generate samples believed to be hard to produce classically. Training Born machines on realistic quantum hardware, however, requires costly measurements to estimate the loss function and its gradients. For certain models and loss functions, training can instead be performed entirely on a classical computer, reserving quantum hardware for sampling from the trained model. Existing approaches have largely focused on binary outcomes or collision-free output regimes. In this work, we overcome these restrictions by exploiting the spectral representation of the maximum mean discrepancy, which expresses the loss in terms of the characteristic functions of the target and model distributions. This formulation accommodates integer-valued data and allows both the kernel and the underlying group structure to be chosen according to the properties of the data. For bosonic models with photon-number-resolving measurements, these characteristic functions correspond to expectation values of phase-shifter operators, which admit efficient classical estimation for Boson Sampling and displaced Gaussian Boson Sampling, even with output collisions. We demonstrate our framework on synthetic and real-world datasets using models with up to $1{,}024$ modes and $6{,}297{,}600$ parameters. Our results suggest that retaining non-binary outcomes can reduce the required number of modes without compromising training performance.
\end{abstract}
\maketitle

\section{Introduction}
\begin{figure*}[t]
\centering
\begingroup%
\definecolor{penciltext}{gray}{.17}%
\definecolor{pencillead}{gray}{.32}%
\definecolor{pencilrule}{gray}{.45}%
\DeclareFontSeriesDefault[rm]{bf}{b}%
\pgfmathsetlength{\unitlength}{(\linewidth-.79pt)/17.95}%
\begin{tikzpicture}[x=\unitlength,y=\unitlength,line cap=round,line join=round,>={Straight Barb[length=3.3pt,width=3.2pt]},
  every node/.style={font=\normalfont\normalsize,text=penciltext},
  panel/.style={draw=pencilrule,line width=.79pt,line cap=round,dash pattern=on 0pt off 3.18pt,inner sep=0pt},
  heading/.style={anchor=west,xshift=.26\unitlength,yshift=-.42\unitlength,inner sep=0pt,font=\normalfont\normalsize\bfseries},
  box/.style={align=center,inner sep=3pt},
  flow/.style={->,line width=.47pt,draw=pencillead},
  note/.style={align=center,text=pencillead,inner sep=1pt}]
\hypersetup{pdfborder={0 0 0}}
\newcommand*{\figeqref}[1]{\textcolor{penciltext}{\eqref{#1}}}
\newcommand*{\penciloutline}[2]{%
  \draw[#2,line width=.40pt]
    ([xshift=-.45pt,yshift=.15pt]#1.north west)
    .. controls ([yshift=.55pt]#1.north) and ([yshift=-.25pt]#1.north) .. ([xshift=.50pt,yshift=-.10pt]#1.north east)
    -- ([xshift=-.11pt,yshift=-.34pt]#1.south east);
  \draw[#2,line width=.34pt]
    ([xshift=.25pt,yshift=.06pt]#1.south east)
    .. controls ([yshift=-.37pt]#1.south) and ([yshift=.55pt]#1.south) .. ([xshift=-.16pt,yshift=.21pt]#1.south west)
    -- ([xshift=.13pt,yshift=.42pt]#1.north west);}
\node[panel,anchor=south,minimum width=11.05\unitlength,minimum height=2.86\unitlength] (design) at (4.25,.22) {};
\node[panel,anchor=north,minimum width=12.40\unitlength,minimum height=8.67\unitlength] (training) at (4.25,-.17) {};
\node[panel,anchor=north,minimum width=5.20\unitlength,minimum height=6.90\unitlength] (sampling) at (13.40,-.17) {};
\draw[flow] (design.south) -- (training.north);
\draw[flow] (training.east |- sampling.west) -- (sampling.west);

\node[heading] at (design.north west) {A\enspace Loss design};
\node[box,minimum width=5.17\unitlength,minimum height=1.77\unitlength] (group) at (1.55,1.33)
  {\strut\textbf{Outcome group $G$}\\[1.5pt]
   \strut $\mathbb Z^M$: full integer counts\\
   \strut $\mathbb Z_d^M$: counts modulo $d$};
\node[box,minimum width=5.17\unitlength,minimum height=1.77\unitlength] (kernel) at (6.95,1.33)
  {\strut\textbf{Kernel}\\[1.5pt]
   \strut $k\longleftrightarrow \mu$\\
   \strut Sampled phases $\chi\sim \mu$};
\penciloutline{group}{pencilrule}
\penciloutline{kernel}{pencilrule}

\node[heading] at (training.north west) {B\enspace Classical training};
\node[box,minimum width=5.52\unitlength,minimum height=1.25\unitlength] (parameters) at (1.19,-1.77)
  {Model parameters $\bm{\theta}$};
\node[box,minimum width=5.52\unitlength,minimum height=1.25\unitlength] (data) at (7.31,-1.77)
  {Target samples\\$\bm{n}_1,\ldots,\bm{n}_S\sim Q$};
\node[box,minimum width=5.52\unitlength,minimum height=2.24\unitlength] (modelfeature) at (1.19,-4.85)
  {\textbf{Classical evaluation of}\\
   \textbf{model Fourier features}\\[2pt]
   $\varphi_{P_{\bm{\theta}}}(\bm{\omega})=
    \mathbb{E}_{\bm{n}\sim P_{\bm{\theta}}}\!\left[e^{i\bm{\omega}\cdot\bm{n}}\right]$\\[3pt]
   {\footnotesize
    \begin{tabular}{@{}l@{\hspace{3pt}}r@{}}
    BS: Gurvits' estimator & \eqref{eq:fock_estimator}\\
    GBS: moment formula & \figeqref{eq:gaussian_phase_moments}
    \end{tabular}}};
\node[box,minimum width=5.52\unitlength,minimum height=1.78\unitlength] (targetfeature) at (7.31,-4.85)
  {\textbf{Empirical target Fourier features}\\[4pt]
   $\widehat\varphi_Q(\bm{\omega})=\frac1S\sum_i e^{i\bm{\omega}\cdot\bm{n}_i}$};
\node[note] (frequency) at (4.25,-3.16) {Sampled phase\\$\bm{\omega}\sim \mu$};
\node[box,fill=white,minimum width=9.75\unitlength,minimum height=1.13\unitlength] (loss) at (4.25,-6.88)
  {$\displaystyle\operatorname{MMD}_k^2(P_{\bm{\theta}},\widehat Q)=\mathbb E_{\bm{\omega}\sim \mu}\bigl[\lvert\varphi_{P_{\bm{\theta}}}(\bm{\omega})-\widehat\varphi_Q(\bm{\omega})\rvert^2\bigr]$\quad\figeqref{eq:mmdev}};
\node[box,minimum width=6.30\unitlength,minimum height=.78\unitlength] (update) at (4.25,-8.26)
  {Update $\bm{\theta}$ to minimize $\operatorname{MMD}_k^2$};

\foreach \b in {parameters,data,modelfeature,targetfeature,update}{\penciloutline{\b}{pencilrule}}
\penciloutline{loss}{penciltext}
\draw[flow] (parameters.south) -- (modelfeature.north);
\draw[flow] (data.south) -- (targetfeature.north);
\coordinate (fork) at (frequency |- modelfeature);
\draw[flow] (frequency.south) -- (fork) -- (modelfeature.east);
\draw[flow] (fork) -- (targetfeature.west);
\draw[flow] (modelfeature.south) -- (modelfeature |- loss.north);
\draw[flow] (targetfeature.south) -- (targetfeature |- loss.north);
\draw[flow] (loss.south) -- (update.north);
\draw[flow] (update.west) -- (-1.78,0 |- update.west) |- (parameters.west);

\node[heading] at (sampling.north west) {C\enspace Quantum deployment};
\node[note] at (13.40,-1.52) {Deploy optimized\\settings $\bm{\theta}^*$};
\node[box,minimum width=4.52\unitlength,minimum height=.85\unitlength] (counts) at (13.40,-2.62)
  {Photon counts $\bm{n}\sim P_{\bm{\theta}^*}$};
\penciloutline{counts}{pencilrule}
\begin{scope}[shift={(11.53,-3.97)},x=.60\unitlength,y=-.29\unitlength,wire/.style={draw=pencillead,line width=.48pt}]
  \newcommand*{\meshcoupler}[2]{%
    \begin{scope}[shift={(#1,#2)}]
      \draw[wire] (0,0) -- (.13,0) -- (.43,.415)
                  (.57,.415) -- (.87,0) -- (1,0);
      \draw[wire] (0,1) -- (.13,1) -- (.43,.585)
                  (.57,.585) -- (.87,1) -- (1,1);
      \draw[penciltext,fill=pencilrule!40,line width=.39pt] (.28,.415) rectangle (.72,.585);
    \end{scope}}
  \foreach \column in {0,2,4}{
    \foreach \upper in {0,2,4}{\meshcoupler{\column}{\upper}}}
  \foreach \column in {1,3,5}{
    \foreach \upper in {1,3}{\meshcoupler{\column}{\upper}}
    \foreach \outside in {0,5}{\draw[wire] (\column,\outside) -- ++(1,0);}}
  \foreach \mode in {0,...,5}{
    \draw[wire] (-.25,\mode) -- (0,\mode) (6,\mode) -- (6.14,\mode);
    \begin{scope}[shift={(6.14,\mode)}]
      \draw[penciltext,line width=.50pt,fill=white]
        (0,.33) -- (0,-.33) -- (.21,-.33)
        .. controls (.40,-.33) and (.40,.33) .. (.21,.33) -- cycle;
    \end{scope}}
  \node[note,rotate=90] at (-.69,2.5) {Input state};
  \node[note,above=2pt] at (6.316,-.33) {PNR};
\end{scope}
\node[note,text=penciltext] at (13.40,-6.05) {Bosonic circuit $U(\bm{\theta}^*)$};
\end{tikzpicture}%
\endgroup
\caption{Training process of bosonic Born machines with non-binary outcomes.
\textbf{A)} Before training, the group that encodes the outputs and the kernel that fixes MMD$_k^2$ need to be chosen; these are hyperparameters.
A normalized translation-invariant positive-definite kernel $k$ is specified by its spectral measure $\mu$, and the phases corresponding to the chosen group will be sampled from this probability distribution in the randomized evaluation of the MMD$_k^2$. \textbf{B)} Classical training involves sampling frequencies at each optimization step from the probability distribution and for each frequency calculating the empirical target features using the target samples, classically calculating (or estimating) the Fourier features of the model, and finally averaging the squared modulus of their difference over the sampled frequencies. 
Gradients are then calculated, and the model parameters $\bm{\theta}$ are updated to minimize MMD$_k^2$. \textbf{C)} After sufficient convergence is reached, the model parameters are deployed on a physical circuit, from which photon-count samples are drawn.
}
\label{fig:scheme}
\end{figure*}
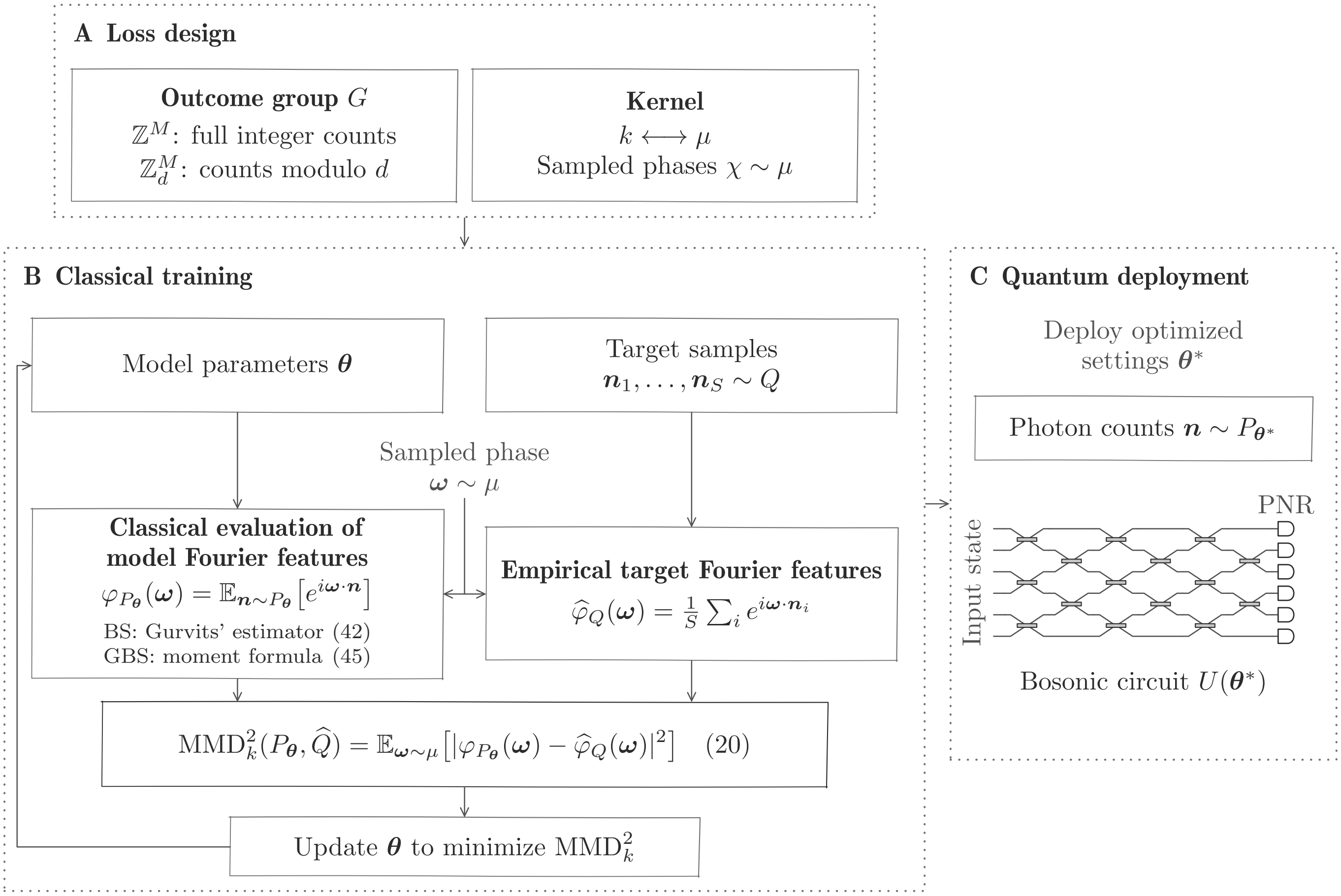

Generative machine learning is a natural application for quantum computing, as measuring a quantum state directly yields samples from a probability distribution that can be hard to sample classically~\cite{benedetti_generative_2019,coyle_born_2020}. A Quantum Circuit Born Machine (QCBM) is a parametrized quantum circuit trained to generate samples from a distribution that approximates a target distribution, where closeness is quantified by a chosen loss function~\cite{cheng_information_2018,liu_differentiable_2018}. The hardness claim rests on sampling-based proposals for quantum advantage: under appropriate complexity-theoretic assumptions, the output distributions of certain quantum systems cannot be approximated to sufficiently small total variation distance by efficient classical sampling algorithms. Examples include Fock-state Boson Sampling (BS)~\cite{aaronson2011bosonsampling,bouland_complexity-theoretic_2025}, Gaussian Boson Sampling (GBS)~\cite{hamilton_gaussian_2017,grier_complexity_2022}, instantaneous quantum polynomial-time (IQP) circuits~\cite{bremner2011classical,bremner_average_2016}, fermion sampling with magic input states~\cite{oszmaniec2022fermion}, and random circuit sampling~\cite{bouland2019complexity}. These results motivate using quantum sampling as a resource for generative modeling, although sampling hardness alone does not establish a learning advantage on a given dataset.

A central challenge for QCBMs is efficient training from observed data. Training can be hindered by barren plateaus~\cite{rudolph_trainability_2024}, poor local minima~\cite{anschuetz_quantum_2022}, and costly gradient estimation on quantum hardware~\cite{recio-armengol_train_2025}. Loss functions such as the Kullback--Leibler divergence or total variation distance can require access to probabilities that are computationally costly to evaluate. Furthermore, estimating gradients using standard techniques requires circuit evaluations and repeated measurements to control shot noise~\cite{liu_differentiable_2018,recio-armengol_train_2025}, and error mitigation can introduce additional overhead~\cite{takagi_fundamental_2022}. Together, these costs can make the training loop experimentally impractical even before a potential sampling advantage can be realized.

The cost of this training loop has motivated a ``train on classical, deploy on quantum'' paradigm for circuit classes whose relevant expectation values and parameter derivatives admit efficient classical estimation~\cite{recio-armengol_train_2025}. The squared maximum mean discrepancy (\mmd), a kernel-based discrepancy used in classical and quantum generative learning~\cite{gretton_kernel_2012,li_generative_2015,liu_differentiable_2018}, is particularly suited to this approach. For suitable kernels, it admits a spectral representation as an average of the squared absolute difference between the model and target Fourier expectations~\cite{rahimi_random_2007,ansari_characteristic_2020}. The key observation is that these expectation values can be classically accessible even when sampling from the full model distribution is believed to be hard~\cite{recio-armengol_train_2025}. This permits the optimization loop to run classically using empirical target features, reserving quantum hardware for sampling from the trained model. This strategy has been developed for IQP circuits~\cite{recio-armengol_train_2025,lerch_iqp_2026}, fermionic Born machines~\cite{bako_fermionic_2025}, and bosonic models~\cite{gottlieb_efficient_2026,kurkin_universality_2026,kolarovszki_generative_2026}.

Until recently, this strategy had been applied only to binary distributions, mostly with a Gaussian-kernel \mmd. This is the setting of the initial IQP models and subsequent fermionic approaches~\cite{recio-armengol_train_2025, bako_problem-informed_2026,bako_fermionic_2025}. Earlier photon-counting proposals also focused on binary outputs, using either dilute-regime occupation patterns, in which collisions are negligible~\cite{kurkin_universality_2026,gottlieb_efficient_2026}, or parity and threshold measurements that coarse-grain the outcomes into binary data~\cite{kolarovszki_generative_2026}. Photon-number-resolving (PNR) measurements~\cite{lita_counting_2008,madsen2022quantum}, however, naturally produce integer-valued outcomes, and this extra structure has not yet been utilized in such models. Experimental progress and the scalability of photonic systems provide further motivation for photonic generative models~\cite{zhong_quantum_2020,deng_gaussian_2023,liu_robust_2025}: programmable boson samplers support sampling-based quantum advantage experiments~\cite{madsen2022quantum}, while accessible photonic platforms and machine learning demonstrations show how these systems can be used for data-processing tasks~\cite{arrazola2021quantum,maring2024versatile,cimini2026large}.

Building on earlier work on kernel methods in machine learning~\cite{fukumizu_characteristic_2008,sriperumbudur_hilbert_2010,muandet_kernel_2017}, we extend the \mmd training framework to BS and GBS with non-binary outputs, so that the full photon-count record can be used in training. Using harmonic analysis on abelian groups~\cite{bochner_lectures_2016}, we express \mmd for translation-invariant positive-definite kernels as a weighted discrepancy between characteristic functions. The same bosonic state-preparation and photon-number-measurement architecture can then be trained using different groups over the outcome space, such as $\mathbb Z_d^M$ or $\mathbb Z^M$ for $M$ modes, and kernels chosen to reflect the structure of different datasets. The group determines the available Fourier features, while the kernel determines how they are weighted. Changing the group or kernel changes the objective without requiring a change of optical architecture, as illustrated in \Cref{fig:scheme}.

Crucially, the required Fourier features remain accessible to classical computation. For photon-count outcomes, each Fourier feature corresponds to a phase-shifter operator whose expectation value gives the characteristic function of the output distribution at the corresponding frequency. With collision-free Fock inputs, these expectations admit efficient randomized additive estimation, and for displaced Gaussian states they can be evaluated exactly in closed form. In both cases, no coarse-graining of the photon counts is required, and output collisions are allowed.

Our numerical experiments cover both model families and several datasets. 
In the gene-sequence experiment, the native four-symbol model reaches a lower test \mmd at all three evaluated localities and needs only half as many modes as the binary model.We also show that the limited expressivity of a single Gaussian model can be partially mitigated by a classical mixture of such models, which is trained with the same estimator and procedure. In addition, for count data with a fixed total, a Fock-state boson sampler satisfies this constraint by construction through its fixed photon number. Finally, we trained a Gaussian model with $1{,}024$ modes and more than six million parameters.

Independent works have explored related extensions beyond binary outputs using qudit IQP circuits~\cite{banks_qudit_2026} and group Fourier methods for discrete alphabets~\cite{huang2026spectral}, as well as Fourier-based models for continuous data~\cite{tuysuz2026quantum}. Further independent work on photonic generative models has also considered non-Gaussian stationary kernels~\cite{gottlieb_efficient_2026} and continuous-valued outputs from homodyne detection~\cite{le2026interpretable}. These studies complement our treatment of the outcome group and kernel as separate choices within a common bosonic training framework.

The rest of the paper is structured as follows. \Cref{sec:prelims} reviews linear optics, Boson Sampling, and training via maximum mean discrepancy, while \Cref{sec:gen_framework} presents the generalized group-based training framework; \Cref{sec:bosonic_models} utilizes it in bosonic QCBMs and discusses the efficient evaluation of their Fourier features, and subsequently \Cref{sec:num} presents the extensive numerical experiments supporting our proposal.

\section{Preliminaries}\label{sec:prelims}
\subsection{Recap: basics of linear optics and Gaussian states}
In this section, we briefly review the basic concepts of linear optics and Gaussian states that will be used throughout. For a more comprehensive treatment, see Refs.~\cite{Adesso_2014,serafini_quantum_2017}.

We start from the bosonic Fock space modeling $M$ bosonic modes, defined by
\begin{equation}
  \mathcal{F}\!\left(\mathbb{C}^{M}\right) =\bigoplus_{N=0}^{\infty}\operatorname{Sym}^{N}\!\left(\mathbb{C}^{M}\right), \label{eq:fock_space_decomposition}
\end{equation}
where the $N$-particle sector $\operatorname{Sym}^{N}\!\left(\mathbb{C}^{M}\right)$ is the Hilbert space describing $N$ identical bosons distributed among the $M$ modes. The natural orthonormal basis of the bosonic Fock space is given by Fock basis states $\ket{\bm{n}}=\ket{n_{1},\ldots,n_{M}},$ where $n_j \in \mathbb{N}_0$ is the occupation number of mode $j$.
Associated with each mode we define the bosonic annihilation and creation operators $\hat a_j$ and $\hat a_j^\dagger$ (collectively referred to as ladder operators), which satisfy canonical commutation relations
\begin{equation}
  [\hat a_j,\hat a_k^\dagger] = \delta_{jk}\mathbbm{1}, \qquad [\hat a_j,\hat a_k] = [\hat a_j^\dagger,\hat a_k^\dagger] = 0. \label{eq:bosonic_commutation_relations}
\end{equation}
Their action on Fock basis states is
\begin{align}
  \begin{split}
    \hat a_j \ket{n_1,\ldots,n_j,\ldots,n_M} &= \sqrt{n_j}\, \ket{\ldots,n_j-1,\ldots},\\
    \hat a_j^\dagger \ket{n_1,\ldots,n_j,\ldots,n_M} &= \sqrt{n_j+1}\, \ket{\ldots,n_j+1,\ldots}.
  \end{split}
\end{align}
Moreover, the mode-number operators and total particle-number operator are defined as $\hat n_j \coloneqq \hat a_j^\dagger \hat a_j$ and $\hat N \coloneqq \sum_{j=1}^{M}\hat n_j.$

A passive linear-optical interferometer parametrized by $U\in\mathrm{U}(M)$ and modeled by the operator $\hat{\mathcal{U}}(U)$ acts on the creation operators as
\begin{equation}
  \hat{\mathcal{U}}(U)\hat{a}_{j}^{\dagger}\hat{\mathcal{U}}(U)^{\dagger} = \sum_{k=1}^{M}U_{kj}\hat{a}_{k}^{\dagger}.
\end{equation}
It preserves the total photon number and therefore leaves each $N$-particle sector invariant.

To describe squeezing and displacement, which can change the total photon number, it is convenient to work with the Hermitian quadrature operators \mbox{$\hat{x}_j\coloneqq(\hat a_j+\hat a_j^\dagger)/\sqrt{2}$} and \mbox{$\hat{p}_j\coloneqq(\hat a_j-\hat a_j^\dagger)/(i\sqrt{2})$}.
Collecting them into a vector gives
\begin{equation}\label{eq:quadrature_vector}
  \begin{gathered}
    \hat{\bm{\chi}}=(\hat{x}_1,\ldots,\hat{x}_M,\hat{p}_1,\ldots,\hat{p}_M)^T,\\
    [\hat{\chi}_i,\hat{\chi}_j]=i\Omega_{ij}\mathbbm{1}, \qquad \Omega= \begin{bmatrix}0&\mathbbm{1}\\-\mathbbm{1}&0\end{bmatrix}.
  \end{gathered}
\end{equation}
For a state $\rho$ with finite second moments, the mean vector and covariance matrix are
\begin{equation}
  \mu_i=\operatorname{Tr}\!\left[\rho\hat{\chi}_i\right], \qquad \Sigma_{ij}=\operatorname{Tr}\!\left[\rho\{\hat{\chi}_i-\mu_i\mathbbm{1},\hat{\chi}_j-\mu_j\mathbbm{1}\}\right], \label{eq:gaussian_first_second_moments}
\end{equation}
where $\{A,B\}=AB+BA$. Gaussian states have Gaussian Wigner functions and are completely specified by these first and second moments~\cite{weedbrook_gaussian_2012}. With our covariance convention, the vacuum has $\bm{\mu}=\bm{0}$ and $\Sigma=\mathbbm{1}_{2M}$. States with $\bm{\mu}=\bm{0}$ are called centered or undisplaced.

Gaussian unitaries map Gaussian states to Gaussian states, and in the Heisenberg picture, they act on the quadratures by an affine symplectic transformation,
\begin{equation}\label{eq:gaussian_affine_transformation}
  \begin{gathered}
    \hat{\mathcal{U}}_{\mathrm{G}}^{\dagger}\hat{\bm{\chi}}\hat{\mathcal{U}}_{\mathrm{G}} =S\hat{\bm{\chi}}+\bm{d}, \qquad S\Omega S^T=\Omega,\\
    \bm{\mu}\mapsto S\bm{\mu}+\bm{d},\quad \Sigma\mapsto S\Sigma S^T,
  \end{gathered}
\end{equation}
with $S\in\mathrm{Sp}(2M,\mathbb{R})$ and $\bm{d}\in\mathbb{R}^{2M}$. This description includes passive linear interferometers, squeezing, and displacement, and will be used for the Gaussian models below.

\subsection{Boson Sampling and Gaussian Boson Sampling}\label{sec:boson_sampling}
The conventional Boson Sampling experiment begins with a collision-free Fock state containing one photon in each of the first $N$ modes,
\begin{equation}\label{eq:cfstate}
  \ket{\psi_{\mathrm{in}}}=\ket{\bm{s}} \coloneqq |\underbrace{1,1,\ldots,1}_{N},\underbrace{0,0,\ldots,0}_{M-N}\rangle.
\end{equation}
A passive interferometer transforms this input before PNR measurements produce an occupation vector $\bm{n}=(n_1,\ldots,n_M)\in\mathbb{N}_0^M$ satisfying $\sum_{j=1}^M n_j=N$. For a general $N$-photon input occupation vector $\bm{s}=(s_1,\ldots,s_M)$ and output $\bm{n}$, the corresponding probability is
\begin{equation}
  P_U(\bm{n}\mid\bm{s}) = \frac{\left|\operatorname{per}\!\left(U_{\bm{n},\bm{s}}\right)\right|^2}{\bm{n}!\,\bm{s}!},
\end{equation}
where $\bm{n}!\coloneqq\prod_{j=1}^M n_j!$, $\bm{s}!\coloneqq\prod_{j=1}^M s_j!$, and $U_{\bm{n},\bm{s}}$ is obtained from $U$ by repeating row $j$ exactly $n_j$ times and column $j$ exactly $s_j$ times.

Gaussian Boson Sampling retains the passive interferometer and PNR measurements but replaces the fixed-photon-number input with a product of single-mode squeezed-vacuum states~\cite{hamilton_gaussian_2017,kruse_detailed_2019}:
\begin{equation}\label{eq:squeezed_state}
    \ket{\bm{r}} \coloneqq S(\bm{r}) \ket{\bm{0}}, \qquad S(\bm{r}) \coloneqq \exp(\frac{1}{2}\sum_{i=1}^M r_i [\hat a_i^2 - (\hat a_i^\dagger)^2]),
\end{equation}
where $\ket{\bm{0}}$ denotes the multimode vacuum, $S(\bm{r})$ is the multimode squeezing gate, and $\bm{r} \in [0, \infty)^M$. The output probabilities involve hafnians of matrices constructed from the covariance matrix. Because squeezed vacuum creates photons in pairs, its output distribution is supported only on outcomes with an even total photon number.

Generalized GBS architectures may also include displacement operations, loss, or mixed Gaussian inputs~\cite{weedbrook_gaussian_2012,kruse_detailed_2019}. Here, we focus on displaced GBS, with squeezed coherent input states
\begin{equation}
  \begin{gathered}
    \ket{\bm{r}, \bm{\alpha}} \coloneqq D(\bm{\alpha}) S(\bm{r})\ket{\bm{0}},\\
    D(\bm{\alpha})\coloneqq\exp\!\left(\sum_{j=1}^{M} \left(\alpha_j\hat a_j^\dagger-\overline{\alpha_j}\hat a_j\right)\right),
  \end{gathered}
\end{equation}
where $\bm{\alpha}\in\mathbb C^M$, $D(\bm{\alpha})$ is the multimode displacement gate, and $S(\bm{r})$ is defined in \Cref{eq:squeezed_state}.
Displacement allows odd-photon-number outcomes and leads to probabilities described by loop hafnians~\cite{li2025complexity_transition_dgbs}. This provides a model for non-binary count data without imposing a fixed-sum or parity constraint.

Computing permanents and hafnians exactly is $\#\mathrm{P}$-hard in the worst case~\cite{valiant_complexity_1979,hamilton_gaussian_2017}. Sampling hardness requires separate complexity arguments: efficient exact classical sampling from suitable BS and GBS families would collapse the polynomial hierarchy, while approximate-sampling hardness additionally relies on average-case hardness assumptions and suitable anticoncentration bounds~\cite{aaronson2011bosonsampling,hamilton_gaussian_2017,grier_complexity_2022}. The original approximate-sampling arguments concern the dilute regime, with at least quadratically many modes in the photon number, $M=\Omega(N^2)$~\cite{aaronson2011bosonsampling,grier_complexity_2022}. Subsequent work provides hardness evidence in the saturated regime, $M=\Theta(N)$, where outcomes with two or more photons in the same output mode (collisions) are common, for Fock-state BS and suitable GBS families~\cite{bouland_complexity-theoretic_2025}. For GBS, these scalings refer to the mean photon number or to typical photon-number sectors. Recent preprints by Koehler and Leung~\cite{koehler_anticoncentration_2026} and by Zhao~\cite{zhao_local_2026} report proofs of anticoncentration for complex Gaussian permanents and complex symmetric Gaussian hafnians, respectively, relevant to the dilute-regime BS and GBS analyses. In the saturated regime, average anticoncentration over Haar-random interferometers and uniformly chosen output occupations has been established for Fock-state BS~\cite{kolarovszki_anticoncentration_2026,mhiri_anticoncentration_2026}. High-precision average-case probability-estimation hardness also holds for threshold and parity BS in the saturated regime~\cite{go_threshold_2026}.

The displaced family contains ordinary GBS at $\bm{\alpha}=\bm{0}$, so an efficient classical sampler valid throughout this family would also simulate ordinary GBS under the same accuracy requirements. At nonzero displacement, Ref.~\cite{li2025complexity_transition_dgbs} gives conditional hardness evidence in low-displacement regimes and classical approximation algorithms for certain displacement-dominated instances. The average-case hardness results above concern random interferometers drawn from the ensembles specified in the cited works.

\subsection{Maximum mean discrepancy in quantum generative modeling}\label{sec:mmd_preliminaries}
Training a generative model requires a loss that compares its distribution with a target distribution represented by observed data. Total variation distance and Kullback--Leibler divergence are natural choices, but evaluating them directly can be costly when model probabilities are inaccessible. This is common for \emph{implicit generative models}, which provide a sampling procedure without necessarily allowing efficient evaluation of individual outcome probabilities~\cite{mohamed_learning_2016}. Maximum mean discrepancy (MMD) offers an alternative based on feature expectations and, for bounded, efficiently evaluable kernels, it can be efficiently estimated from samples using kernel evaluations~\cite{gretton_kernel_2012,recio-armengol_train_2025}.

Let $\mathcal X$ be the outcome space, and let $P$ and $Q$ be the probability distributions on $\mathcal X$ that we wish to compare. A \emph{feature map} $\phi:\mathcal X\to\mathcal H$ maps outcomes into a Hilbert space. Its inner products define a kernel,
\begin{equation}
  k(\bm{x},\bm{y})=\langle\phi(\bm{x}),\phi(\bm{y})\rangle_{\mathcal H}, \label{eq:kernel_feature_map}
\end{equation}
where the inner product is conjugate-linear in its first argument. A probability distribution is then represented by the average of its features, its \emph{mean embedding},
\begin{equation}
  \mu_P\coloneqq\mathbb E_{\bm{x}\sim P}[\phi(\bm{x})]. \label{eq:kernel_mean_embedding}
\end{equation}
We assume that the feature map is measurable and that these expectations exist.

The maximum mean discrepancy between $P$ and $Q$ is the distance between their mean embeddings,
\begin{equation}
  \operatorname{MMD}_k(P,Q)\coloneqq\|\mu_P-\mu_Q\|_{\mathcal H}. \label{eq:mmd_mean_distance}
\end{equation}
Expanding the squared norm gives
\begin{equation}\label{eq:mmd_kernel_expectations}
  \begin{aligned}
    \operatorname{MMD}_k^2(P,Q) ={}& \mathbb E_{\bm{x},\bm{x}'\sim P}[k(\bm{x},\bm{x}')]
    +\mathbb E_{\bm{y},\bm{y}'\sim Q}[k(\bm{y},\bm{y}')] \\
    &{}-2\operatorname{Re}\Bigl(\mathbb E_{\substack{\bm{x}\sim P\\\bm{y}\sim Q}}[k(\bm{x},\bm{y})]\Bigr),
  \end{aligned}
\end{equation}
where draws appearing together in each expectation are independent.

The last expression depends only on the kernel, so neither the feature map nor the Hilbert space needs to be constructed explicitly. Conversely, every positive-definite kernel determines a unique reproducing kernel Hilbert space (RKHS), with canonical feature map $\phi(\bm{x})=k(\cdot,\bm{x})$ and reproducing property $f(\bm{x})=\langle k(\cdot,\bm{x}),f\rangle_{\mathcal H}$~\cite{aronszajn_theory_1950}. Here, \emph{positive definite} means that
\begin{equation}
  \sum_{i,j=1}^{n}\overline{c_i}c_j k(\bm{x}_i,\bm{x}_j)\geq0 \qquad\text{for all }n,\ \bm{x}_i\in\mathcal X,\ c_i\in\mathbb C. \label{eq:kernel_positive_definiteness}
\end{equation}
A kernel is \emph{characteristic} if the mean embedding $P\mapsto\mu_P$ is injective. In that case, $\operatorname{MMD}_k(P,Q)=0$ if and only if $P=Q$, and MMD is a metric. We note that for a general positive-definite kernel, it is only a pseudometric~\cite{fukumizu_characteristic_2008,sriperumbudur_hilbert_2010}.

For a QCBM, the model distribution is
\begin{equation}
  P_{\bm{\theta}}(\bm{x})=\bra{\bm{x}}\rho_{\bm{\theta}}\ket{\bm{x}},
\end{equation}
and training minimizes $\operatorname{MMD}_k^2(P_{\bm{\theta}},Q)$, where $\bm{\theta}$ is the vector of model parameters. Expressing the \mmd through the kernel, as in \Cref{eq:mmd_kernel_expectations}, allows its estimation from the model and target samples. To perform the training loop classically, we will instead express the loss through model expectations that admit classical evaluation or estimation, as in Refs.~\cite{recio-armengol_train_2025,lerch_iqp_2026}.

For this purpose, it is convenient to identify outcomes with elements of an abelian group $G$, or a subset of it, and use \emph{translation-invariant} kernels $k(\bm{x},\bm{y})=\kappa(\bm{x}-\bm{y})$. Photon counts naturally lie in $\mathbb N_0^M\subset\mathbb Z^M$, while length-$M$ strings over a $d$-letter alphabet can be identified with elements of $\mathbb Z_d^M$, with coordinatewise addition modulo $d$. These are choices of how the data are represented, rather than requirements imposed by the \mmd itself. The next section explains the Fourier features associated with each choice.

\section{Maximum mean discrepancy in the frequency domain}\label{sec:gen_framework}

In this section, we develop a frequency-domain formulation of the \mmd that provides the foundation for classical loss estimation in quantum generative models. We first establish its spectral representation and then show how this representation enables Monte Carlo estimation of the loss with explicit sample-complexity guarantees.

\subsection{Characters and spectral representation}
We begin with a general formulation for translation-invariant kernels on a (locally compact) abelian group $G$, which encompasses both integer-valued outcomes, $G=\mathbb Z^M$, and finite alphabets, $G=\mathbb Z_d^M$. The representation follows from Bochner's theorem and the spectral theory of kernel mean embeddings~\cite{fukumizu_characteristic_2008,sriperumbudur_hilbert_2010}.

A \emph{character} is a continuous function $\chi:G\to U(1)$ that satisfies $\chi(\bm x+\bm y)=\chi(\bm x)\chi(\bm y)$. Characters form the \emph{dual group} $\widehat G$ under pointwise multiplication. They provide natural Fourier features for mean embeddings: the feature of a distribution $P$ at $\chi$ is
\begin{equation}
  \varphi_P(\chi)\coloneqq\mathbb E_{\bm x\sim P}[\chi(\bm x)]. \label{eq:characteristic_function_general}
\end{equation}
We normalize the kernel by $\kappa(\bm0)=1$, so that the spectral measure below is a probability measure.

\begin{theorem}[Spectral $\mathrm{MMD}^2$]\label{st:specmmd}
Let $P$ and $Q$ be regular Borel probability measures on a locally compact abelian group $G$, and let $k(\bm x,\bm y)=\kappa(\bm x-\bm y)$ be a continuous positive-definite kernel with $\kappa(\bm0)=1$. There is a unique regular Borel probability measure $\mu$ on $\widehat G$ such that
\begin{equation}
  \kappa(\bm z)=\int_{\widehat G}\chi(\bm z)\,\mathrm d\mu(\chi). \label{eq:bochner_general}
\end{equation}
The squared MMD is
\begin{equation}\label{eq:mmdev}
  \begin{aligned}
    \operatorname{MMD}_k^2(P,Q)&=\int_{\widehat G}|\varphi_P(\chi)-\varphi_Q(\chi)|^2\,\mathrm d\mu(\chi)\\
    &=\mathbb E_{\chi\sim\mu}\bigl[\lvert\varphi_P(\chi)-\varphi_Q(\chi)\rvert^2\bigr].
  \end{aligned}
\end{equation}
Characteristicness is not required for this identity.
\end{theorem}
\noindent Thus the squared MMD is the squared $L^2(\mu)$ distance between the characteristic functions of $P$ and $Q$; see \Cref{app:lca_spectral_proof} for the proof.

It is apparent from \Cref{eq:bochner_general} that the kernel can be expressed as the inverse Fourier transform of the probability measure, and Bochner's theorem guarantees uniqueness. Thus, an instance of the \mmd can be defined either by the kernel in real space or by the probability measure in spectral space.

\subsubsection*{Integer-valued outcomes}
On $\mathbb Z^M$, all characters have the form
\begin{equation}
  \chi_{\bm\omega}(\bm n)=e^{i\bm n\cdot\bm\omega}, \qquad\bm\omega\in[-\pi,\pi)^M. \label{eq:integer_characters}
\end{equation}
Thus $\widehat{\mathbb Z^M}\cong\mathbb T^M=U(1)^M$, represented by phase vectors with addition modulo $2\pi$. The Fourier feature is the characteristic function
\begin{equation}
  \varphi_P(\bm\omega) \coloneqq\mathbb E_{\bm n\sim P}[e^{i\bm n\cdot\bm\omega}]=\sum_{\bm n\in\mathbb Z^M}P(\bm n)e^{i\bm n\cdot\bm\omega}. \label{eq:characteristic_function_integer}
\end{equation}
The spectral measure $\mu$ now lives on this phase space, with
\begin{equation}
  \kappa(\bm n)=\int_{[-\pi,\pi)^M}e^{i\bm n\cdot\bm\omega}\,\mathrm d\mu(\bm\omega), \label{eq:fourier_kernel}
\end{equation}
and \Cref{st:specmmd} gives
\begin{equation}
  \operatorname{MMD}_k^2(P,Q)=\int_{[-\pi,\pi)^M} |\varphi_P(\bm\omega)-\varphi_Q(\bm\omega)|^2\,\mathrm d\mu(\bm\omega). \label{eq:spectral_mmd_integer}
\end{equation}

When $\mu$ is absolutely continuous with respect to Lebesgue measure on $\mathbb T^M$, we write $\mathrm d\mu(\bm\omega)=\widehat\kappa(\bm\omega)\,\mathrm d\bm\omega$, where $\widehat\kappa$ is the spectral density, i.e., the Fourier transform of $\kappa({\bm{n}})$. If $\kappa\in\ell^1(\mathbb Z^M)$, \Cref{eq:spectral_density_integer} gives this density as an absolutely convergent Fourier series. We retain $\mathrm d\mu$ in \Cref{eq:spectral_mmd_integer} to include kernels such as the one in \Cref{sec:kernels}, where each mode has a Dirac point mass at phase zero.

\subsubsection*{Finite alphabets}
For $G=\mathbb Z_d^M$, with $d\geq2$, the dual group is again $\mathbb Z_d^M$. Its characters are the same phase functions at discrete frequencies:
\begin{equation}
  \bm\omega_{\bm r}\coloneqq\frac{2\pi}{d}\bm r, \qquad\chi_{\bm r}(\bm n)=e^{i\bm n\cdot\bm\omega_{\bm r}}, \qquad\bm r,\bm n\in\mathbb Z_d^M. \label{eq:finite_characters}
\end{equation}
Here, $\varphi_P(\bm\omega_{\bm r})=\mathbb E_{\bm n\sim P}[\chi_{\bm r}(\bm n)]$ is independent of the representatives chosen for the residues. The spectral measure consists of the nonnegative Fourier weights
\begin{equation}\label{eq:finite_fourier_weights}
  \begin{gathered}
    \widehat\kappa(\bm r) \coloneqq\frac1{d^M}\sum_{\bm n\in\mathbb Z_d^M} \kappa(\bm n)e^{-i\bm n\cdot\bm\omega_{\bm r}},\\
    \kappa(\bm n)=\sum_{\bm r\in\mathbb Z_d^M} \widehat\kappa(\bm r)\chi_{\bm r}(\bm n).
  \end{gathered}
\end{equation}
They sum to one, and the squared MMD is
\begin{equation}
  \operatorname{MMD}_k^2(P,Q)=\sum_{\bm r\in\mathbb Z_d^M}\widehat\kappa(\bm r) |\varphi_P(\bm\omega_{\bm r})-\varphi_Q(\bm\omega_{\bm r})|^2. \label{eq:mmdsum}
\end{equation}
For $d=2$, the characters are parity functions and with the Gaussian kernel the expression reduces to the binary loss used in Ref.~\cite{recio-armengol_train_2025}.

The group determines which Fourier features are available. Using $\mathbb Z^M$ retains the full integer-valued output, while using $\mathbb Z_d^M$ compares counts modulo $d$. The latter identification preserves the original outcomes when their support lies in $\{0,\ldots,d-1\}^M$. In particular, $d>N$ suffices for a fixed-$N$ Fock input, while an unbounded Gaussian output requires $\mathbb Z^M$ to retain the full count record.

\subsection{Classical estimation} \label{sec:classical_estimation}

The expectation in \Cref{eq:mmdev} permits Monte Carlo evaluation without enumerating the frequency space, provided that the spectral measure can be sampled efficiently~\cite{rahimi_random_2007,ansari_characteristic_2020}. For $\mathbb Z^M$ and $\mathbb Z_d^M$, sampling a character means drawing a phase vector from the probability distribution associated with the kernel.

Given the Fourier features of $P$ and $Q$, the \mmd is estimated by averaging the squared feature difference over $N_{\mathrm{freq}}$ characters sampled from $\mu$,
\begin{equation}\label{eq:spectral_loss_estimator}
  \widehat{\operatorname{MMD}}_k^2 \coloneqq \frac1{N_{\mathrm{freq}}}\sum_{\ell=1}^{N_{\mathrm{freq}}} \bigl|\varphi_{P}(\chi_\ell)-\varphi_Q(\chi_\ell)\bigr|^2.
\end{equation}
However, suppose we have exact access to the target distribution's Fourier features and access to the Fourier features of $P$ only through an estimator $\widehat{\varphi}_P(\chi_\ell)$:
\begin{equation}\label{eq:feature_estimator}
  \widehat\varphi_P(\chi) \coloneqq \frac1{N_{\mathrm{est}}}\sum_{m=1}^{N_{\mathrm{est}}} G_m(\chi),
\end{equation}
where $G_m$ are complex random variables with magnitude less than or equal to 1. Substituting $\widehat\varphi_P$ into \Cref{eq:spectral_loss_estimator} would give a biased estimate, since the squared modulus adds the variance of this estimator to each term. We can subtract the estimated variance of the sample mean to obtain an unbiased estimate
\begin{equation}\label{eq:sampled_spectral_loss_estimator}
  \widehat{\operatorname{MMD}}_k^2 \coloneqq \frac1{N_{\mathrm{freq}}}\sum_{\ell=1}^{N_{\mathrm{freq}}} X_\ell,
\end{equation}
where
\begin{equation}
  \begin{aligned}
    \label{eq:feature_variance_correction}X_\ell &\coloneqq \bigl|\widehat\varphi_P(\chi_\ell)-\varphi_Q(\chi_\ell)\bigr|^2 \\
    &\quad {}-\frac{1}{N_{\mathrm{est}}(N_{\mathrm{est}}-1)}\sum_{m=1}^{N_{\mathrm{est}}} \bigl|G_m(\chi_\ell)-\widehat\varphi_P(\chi_\ell)\bigr|^2.
  \end{aligned}
\end{equation}

\begin{lemma}[Classical estimation with sampled features]\label{lem:sampled_spectral_loss}
In the setting of \Cref{st:specmmd}, draw $N_{\mathrm{freq}}$ characters $\chi_\ell$ independently from $\mu$. For each $\chi_\ell$, draw a fresh set of $N_{\mathrm{est}}\geq2$ independent samples $G_m(\chi_\ell)$ with $|G_m(\chi_\ell)|\leq1$ and mean $\varphi_P(\chi_\ell)$ conditional on $\chi_\ell$. Assume we have access to the exact Fourier features of $Q$, denoted by $\varphi_Q(\chi_\ell)$. Then the estimator in \Cref{eq:sampled_spectral_loss_estimator} is unbiased for $\operatorname{MMD}_k^2(P,Q)$. For any $\epsilon>0$ and $\delta\in(0,1)$, its additive error is at most $\epsilon$ with probability at least $1-\delta$ whenever
\begin{equation}
  N_{\mathrm{freq}}\geq\frac{25}{2\epsilon^2}\log\frac{2}{\delta}. \label{eq:sampled_spectral_loss_sample_count}
\end{equation}
\end{lemma}

\begin{proof}
    Conditional on $\chi_\ell$, the sample variance divided by $N_{\mathrm{est}}$ estimates the variance of $\widehat\varphi_P(\chi_\ell)$ without bias. Subtracting it gives $\mathbb E[X_\ell\mid\chi_\ell]=|\varphi_P(\chi_\ell)-\varphi_Q(\chi_\ell)|^2$, so averaging over $\chi_\ell$ proves that the estimator is unbiased by \Cref{eq:mmdev}.

    Since $|G_m|\leq1$, the mean squared deviation from $\widehat\varphi_P$ is at most the mean of $|G_m|^2$, hence at most one. Dividing by $N_{\mathrm{est}}-1\geq1$ places the variance correction in $[0,1]$. Since $|\widehat\varphi_P-\varphi_Q|^2\leq4$, the independent summands $X_\ell$ lie in $[-1,4]$, an interval of length five. Applying the two-sided Hoeffding's inequality to their average gives
    \begin{equation}
      \Pr\!\left(\left|\widehat{\operatorname{MMD}}_k^2-\operatorname{MMD}_k^2(P,Q)\right|>\epsilon\right)
      \leq 2e^{-2N_{\mathrm{freq}}\epsilon^2/25}.
    \end{equation}
    Under \Cref{eq:sampled_spectral_loss_sample_count}, the right-hand side is at most $\delta$.
\end{proof}

The estimate is thus efficient whenever $\mu$ can be sampled efficiently, and the features can be computed or estimated efficiently. In \Cref{sec:bosonic_models}, we show that Gaussian features can be evaluated in closed form and Fock-state features can be estimated to additive precision in polynomial time.

In practice, we have access to the distribution $Q$ only through a fixed set of samples $q_1,\cdots,q_S$, and to its Fourier features through its empirical evaluation using the samples, i.e.,
\begin{equation}
    \widehat{\varphi}_Q(\chi)=\varphi_{\hat{Q}}(\chi)=\frac{1}{S}\sum_{i=1}^S \chi(q_i),
\end{equation}
where $\hat{Q}$ is the empirical distribution obtained from the samples.
For fixed $P$ and a fixed training set, \Cref{lem:sampled_spectral_loss} gives an unbiased estimate of $\operatorname{MMD}_k^2(P,\hat Q)$, since the empirical Fourier features are available exactly. During training, we need to be careful not to overfit the training data.

\section{Bosonic Born machines beyond binary data}\label{sec:bosonic_models}

The spectral form of the \mmd in \Cref{eq:spectral_mmd_integer,eq:mmdsum} compares the model and the data only through their characteristic functions, one frequency at a time. The target characteristic function is the average of a character over the training set and can be computed efficiently on a classical computer. Classical trainability therefore hinges on whether the model’s characteristic function can be evaluated at a given frequency without running the quantum device. For certain bosonic Born machines, it can.

As we show below, their characteristic function is the expectation value of a multimode phase shifter, which can be computed or estimated classically for the two models we consider: conventional Fock-state Boson Sampling and Gaussian Boson Sampling (see \Cref{sec:boson_sampling}). Crucially, this holds for the full photon-number statistics, and not merely for a coarse-grained version of them. The two models also realize the two groups of \Cref{sec:gen_framework} in a natural way. In Fock-state Boson Sampling, the total photon number is fixed, so the occupation numbers are bounded, and the outcomes can be embedded in $\mathbb{Z}_d^M$. In Gaussian Boson Sampling, the photon numbers are unbounded, and $\mathbb{Z}^M$ can be a natural choice.

Here, we consider bosonic Born machines in which a parametrized $M$-mode bosonic state $\rho_{\bm{\theta}}$ is measured with PNR detectors. Each measurement outcome is an occupation vector $\bm{n}\in\mathbb{N}_0^M$, so the model distribution $P_{\bm{\theta}}(\bm{n})=\bra{\bm{n}}\rho_{\bm{\theta}}\ket{\bm{n}}$ is inherently non-binary: every mode reports how many photons it contains, and not merely whether it is occupied. The characters of such integer-valued outcomes are the phases $e^{i\bm{n}\cdot\bm{\omega}}$, and these are exactly the eigenvalues of the multimode phase-shifter operator
\begin{equation}
    R(\bm{\omega}) \coloneqq \bigotimes_{j=1}^{M}e^{i\omega_j\hat{n}_j} = e^{i\hat{\bm{n}}\cdot\bm{\omega}}, \qquad R(\bm{\omega})\ket{\bm{n}} = e^{i\bm{n}\cdot\bm{\omega}}\ket{\bm{n}}, \label{eq:phase_shifter_operator}
\end{equation}
where we denote $\hat{\bm{n}}=(\hat{n}_1,\ldots,\hat{n}_M)$. Consequently, the characteristic function of the model is a phase-shifter expectation value,
\begin{equation}
    \varphi_{P_{\bm{\theta}}}(\bm{\omega}) = \mathbb{E}_{\bm{n}\sim P_{\bm{\theta}}}\!\left[e^{i\bm{n}\cdot\bm{\omega}}\right] = \operatorname{Tr}\!\left[\rho_{\bm{\theta}}R(\bm{\omega})\right]. \label{eq:character_phase_shifter}
\end{equation}
This is the bosonic generalization of the corresponding qubit character expectation. The phase-shifter operator $R(\bm{\omega})$ takes over the role of the Pauli-$Z$ string $Z_{\bm{a}}$, and the bit string $\bm{a}$ labeling the latter is replaced by a vector of phases. The required phases are determined by the group in which the data are embedded. For $\mathbb{Z}_d^M$, the frequencies are restricted to $\bm{\omega}=2\pi\bm{r}/d$ with $\bm{r}\in\mathbb{Z}_d^M$, and $R(\bm{\omega})$ then depends on the occupation numbers only modulo $d$. For $\mathbb{Z}^M$, the phases range over the whole torus $[-\pi,\pi)^M$, and the photon-number statistics are resolved completely. The binary case is recovered for $d=2$, where the only nontrivial phase is $\pi$ and $R(\pi\bm{a})=(-1)^{\bm{a}\cdot\hat{\bm{n}}}$ is a product of photon-number parity operators, i.e., the observables used to train the parity Gaussian bosonic Born machines of Ref.~\cite{kolarovszki_generative_2026} on binary data.

Combined with the frequency-sampling estimator of \Cref{lem:sampled_spectral_loss}, classical evaluations or estimates of \Cref{eq:character_phase_shifter} yield a fully classical estimate of the \mmd, and the quantum device is needed only after training, to draw photon-number-resolved samples from the optimized model. We now show that this is the case for the BS and GBS models.

\subsection{Boson Sampling Born machines with PNR detectors}\label{sec:fock_models}

Our first model is the trainable counterpart of conventional Boson Sampling, as considered in Refs.~\cite{gottlieb_efficient_2026,kurkin_universality_2026}. A collision-free Fock state of $N$ photons is sent through a parametrized passive interferometer, and the output modes are measured with PNR detectors, as described in \Cref{sec:boson_sampling}. As we show below, the model's characteristic function reduces to a single transition amplitude of a modified interferometer, which can be estimated classically to within additive error in polynomial time.

\begin{definition}[Boson Sampling Born machine (BSBM)]
    \label{def:fock_bbm}
    Let $\bm{s}\in\{0,1\}^M$ be a collision-free input occupation vector with $\sum_{j=1}^{M}s_j=N\le M$, and let $U_{\bm{\theta}}\in\mathrm{U}(M)$ be a parametrized unitary matrix. A \emph{BSBM} is the generative model that prepares the state $\hat{\mathcal{U}}(U_{\bm{\theta}})\ket{\bm{s}}$ and measures it with PNR detectors. Its output distribution is
    \begin{equation}
        P_{\bm{\theta}}(\bm{n}) = \left|\bra{\bm{n}} \hat{\mathcal{U}}(U_{\bm{\theta}}) \ket{\bm{s}}\right|^2 = \frac{\left|\operatorname{per}\!\left((U_{\bm{\theta}})_{\bm{n},\bm{s}}\right)\right|^2}{\bm{n}!}, \label{eq:fock_bbm_distribution}
    \end{equation}
    which is supported on the occupation vectors $\bm{n}\in\mathbb{N}_0^M$ with $\sum_{j=1}^{M}n_j=N$.
\end{definition}

The interferometer can be parametrized by a mesh of beam splitters and phase shifters, for instance in the triangular layout of Reck et al.~\cite{reck_experimental_1994}, in the rectangular layout of Clements et al.~\cite{clements_optimal_2016}, or in the problem-informed Chow-Liu graph-based layout described in Ref.~\cite{kolarovszki_generative_2026}. The Reck and Clements layouts use $M(M-1)/2$ beam splitters and can realize any $M\times M$ unitary matrix, so the model can be trained over the full unitary group.

According to \Cref{eq:character_phase_shifter}, the characteristic function of this model is
\begin{equation}
    \varphi_{P_{\bm{\theta}}}(\bm{\omega}) = \bra{\bm{s}} \hat{\mathcal{U}}(U_{\bm{\theta}})^{\dagger} R(\bm{\omega})\, \hat{\mathcal{U}}(U_{\bm{\theta}}) \ket{\bm{s}}. \label{eq:fock_phase_expectation}
\end{equation}
The phase-shifter operator is itself a passive linear-optical transformation, namely the one corresponding to the diagonal unitary matrix $\diag(e^{i\omega_1},\ldots,e^{i\omega_M})$. The operator enclosed by the input states in \Cref{eq:fock_phase_expectation} is therefore again an interferometer, described by the unitary matrix
\begin{equation}
    V_{\bm{\theta}}(\bm{\omega}) \coloneqq U_{\bm{\theta}}^{\dagger} \diag(e^{i\omega_1},\ldots,e^{i\omega_M})\, U_{\bm{\theta}}, \label{eq:fock_phase_unitary}
\end{equation}
and the characteristic function is one of its transition amplitudes,
\begin{equation}
    \varphi_{P_{\bm{\theta}}}(\bm{\omega}) = \bra{\bm{s}} \hat{\mathcal{U}}\!\left(V_{\bm{\theta}}(\bm{\omega})\right) \ket{\bm{s}} = \operatorname{per}\!\left(V_{\bm{\theta}}(\bm{\omega})_{\bm{s},\bm{s}}\right). \label{eq:fock_phase_permanent}
\end{equation}
Here, $V_{\bm{\theta}}(\bm{\omega})_{\bm{s},\bm{s}}$ is the $N\times N$ submatrix of $V_{\bm{\theta}}(\bm{\omega})$ whose rows and columns correspond to the occupied input modes. For the standard input with one photon in each of the first $N$ modes, it is simply the leading $N\times N$ block.

Computing permanents exactly is $\#\mathrm{P}$-hard~\cite{valiant_complexity_1979}, but training does not require exact values, and additive approximations of the characteristic function suffice. Such approximations can be obtained with the randomized algorithm of Gurvits~\cite{gurvits_complexity_2005}, which estimates the permanent of an $N\times N$ matrix $A$ to within additive error $\eta\lVert A\rVert^N$ in $\mathcal{O}(N^2/\eta^2)$ time at fixed confidence, where $\lVert A\rVert$ denotes the largest singular value of $A$. In our case, $A=V_{\bm{\theta}}(\bm{\omega})_{\bm{s},\bm{s}}$ is a submatrix of a unitary matrix. Hence $\lVert A\rVert\le 1$, and the characteristic function is obtained directly to within additive error $\eta$, as already noted for BSBMs in Ref.~\cite{kurkin_universality_2026}. This yields the following guarantee.

\begin{proposition}[Gurvits' algorithm~\cite{gurvits_complexity_2005}]
    \label{prop:fockev}
    Consider the BSBM of \Cref{def:fock_bbm}. For any $\bm{\omega}\in[-\pi,\pi)^M$, $\bm{\theta} \in [0, 2\pi)^{M^2}$, $\eta>0$, and $\delta\in(0,1)$, there exists a classical randomized algorithm that outputs an estimate $\widehat{\varphi}$ satisfying
    \begin{equation}
        \left|\widehat{\varphi} - \varphi_{P_{\bm{\theta}}}(\bm{\omega})\right| \le \eta \label{eq:fock_estimator_error}
    \end{equation}
    with probability at least $1-\delta$, in time $\mathcal{O}\left(MN^2+N^2\eta^{-2}\log(1/\delta)\right)$.
\end{proposition} 
\noindent The algorithm returns the empirical mean of $\mathcal{O}(\eta^{-2}\log(1/\delta))$ independent samples of the Glynn estimator
\begin{equation}
    Z \coloneqq \prod_{j\in S} x_j\,(W\bm{x})_j, \label{eq:fock_estimator}
\end{equation}
where $S$ is the set of occupied input modes, $W=V_{\bm{\theta}}(\bm{\omega})_{\bm{s},\bm{s}}$, and $\bm{x}=(x_j)_{j\in S}$ is a vector of independent, uniformly random signs. This estimator is unbiased and bounded by $\lVert W\rVert^N\le 1$ in modulus~\cite{gurvits_complexity_2005}, so the stated number of samples follows from Hoeffding's inequality. Each sample requires $\mathcal{O}(N^2)$ operations, and computing $W$ from $U_{\bm{\theta}}$ requires $\mathcal{O}(MN^2)$ operations. Moreover, since the distribution of $\bm{x}$ does not depend on $\bm{\theta}$, differentiating $Z$ with respect to $\bm{\theta}$ yields an unbiased estimator of the gradient of the characteristic function, which can be evaluated on the same samples, e.g., by automatic differentiation.

\subsection{Gaussian bosonic Born machines with PNR detectors}\label{sec:gaussian_models}

Our second model builds on Gaussian Boson Sampling, replacing the Fock-state input with squeezed light. Specifically, we use the displaced GBS architecture of \Cref{sec:boson_sampling}, where squeezed coherent states are injected into the interferometer. The complexity considerations in \Cref{sec:boson_sampling} apply to this model family, while its characteristic function can be evaluated in closed form.

\begin{definition}[Gaussian bosonic Born machine (GBBM)]
    \label{def:gaussian_bbm}
    Let $\hat{\mathcal{U}}_{\mathrm{G}}(\bm{\theta})$ be a parametrized $M$-mode Gaussian unitary, with symplectic matrix $S_{\bm{\theta}}$ and displacement vector $\bm{d}_{\bm{\theta}}$ as in \Cref{eq:gaussian_affine_transformation}. A \emph{GBBM} is the generative model that prepares the state
    \begin{equation}
        \rho_{\bm{\theta}} = \hat{\mathcal{U}}_{\mathrm{G}}(\bm{\theta}) \ket{\bm{0}}\!\bra{\bm{0}} \hat{\mathcal{U}}_{\mathrm{G}}(\bm{\theta})^{\dagger}, \label{eq:gaussian_bbm_state}
    \end{equation}
    where $\ket{\bm{0}}$ is the $M$-mode vacuum, and measures it with PNR detectors. The state $\rho_{\bm{\theta}}$ is Gaussian, with mean vector $\bm{\mu}_{\bm{\theta}}=\bm{d}_{\bm{\theta}}$ and covariance matrix $\Sigma_{\bm{\theta}}=S_{\bm{\theta}}S_{\bm{\theta}}^{T}$, and the output distribution of the model is
    \begin{equation}
        P_{\bm{\theta}}(\bm{n}) = \bra{\bm{n}}\rho_{\bm{\theta}}\ket{\bm{n}}, \qquad \bm{n}\in\mathbb{N}_0^M. \label{eq:gaussian_bbm_distribution}
    \end{equation}
\end{definition}

Here, $\hat{\mathcal{U}}_{\mathrm{G}}(\bm{\theta})$ consists of single-mode squeezing, a passive interferometer, and displacements, and it can be parametrized using the circuit layouts described in Ref.~\cite{kolarovszki_generative_2026}. In contrast to the BSBM, the photon number is neither fixed nor bounded, and every mode can in principle register an arbitrary number of photons. The outcomes are thus genuinely integer-valued, which makes this model a natural choice for count data. For the full count record, the loss takes the form of \Cref{eq:spectral_mmd_integer}. For a $d$-symbol readout, we reduce each measured count modulo $d$ and use \Cref{eq:mmdsum}. In either case, the phase-shifter expectation value of a Gaussian state has an exact closed form in terms of its mean vector and covariance matrix:
\begin{restatable}{proposition}{gbsev}\label{prop:gaussev}
    Let $\rho$ be an $M$-mode Gaussian state with mean vector $\bm{\mu}$ and covariance matrix $\Sigma$. Then
    \begin{equation}\label{eq:gaussian_phase_moments}
      \operatorname{Tr}\!\left[\rho R(\bm{\omega})\right] = \frac{\exp\!\left(-\frac{1}{2} \bm{\mu}^T \Sigma(\bm{\omega})^{-1} \left(\mathbbm{1}-E(\bm{\omega})\right) \bm{\mu}\right)}{\sqrt{\det \Sigma(\bm{\omega})}},
    \end{equation}
    where $E(\bm{\omega}) \coloneqq \diag(e^{i\omega_1},\ldots,e^{i\omega_M})^{\oplus 2}$ and $\Sigma(\bm{\omega}) \coloneqq \left(\mathbbm{1}-E(\bm{\omega})\right)\Sigma / 2 + (\mathbbm{1} + E(\bm{\omega}))/2.$ The square root is the boundary value of the analytic branch obtained by replacing $e^{i\omega_j}$ with $z_j$, $\lvert z_j\rvert<1$, and choosing the branch that is positive at $\bm{z}=\bm{0}$.
\end{restatable}
\noindent The proof of this formula is given in \Cref{app:10}. A closely related characteristic function was used in Ref.~\cite{bressanini_gaussian_2023} to validate GBS experiments through binned photon-number distributions. For the GBBM, the proposition applies to the mean vector $\bm{\mu}_{\bm{\theta}}$ and covariance matrix $\Sigma_{\bm{\theta}}$ of \Cref{def:gaussian_bbm}. Evaluating the determinant and solving the associated linear system then cost $\mathcal{O}(M^3)$ operations using standard matrix-factorization methods~\cite{golub_matrix_2013}, so both the loss and its gradients can be computed efficiently on a classical computer.

The cost can be reduced further when some of the phases vanish. The operator $R(\bm{\omega})$ acts as the identity on every mode $j$ with $\omega_j=0$, so these modes can be traced out. The reduced state is again Gaussian, with mean vector and covariance matrix obtained by deleting the corresponding entries, rows, and columns, and \Cref{prop:gaussev} can be applied to it directly. Consequently, given the state moments, if $\bm{\omega}$ has only $\ell$ nonzero components, the phase-shifter expectation value can be computed in $\mathcal{O}(\ell^3)$ time rather than $\mathcal{O}(M^3)$ time. This is particularly useful when the spectral distribution favors frequencies that are supported on only a few modes.

\section{Numerical demonstrations} \label{sec:num}

In this section, we demonstrate the flexibility and scalability of our framework through numerical experiments spanning different data types, dataset properties, and bosonic models. Building on an initial validation using synthetic GBS data, we showcase training on application-relevant datasets and examine how training can be tailored through the choice of group and the selection of a kernel. We begin by describing the kernels we use through their associated spectral distributions and providing an overview of the framework's relevant tunable hyperparameters. We then specify each target dataset, the chosen group and hyperparameters, and the corresponding results. Finally, we discuss the experimental feasibility of our trained models.

\subsection{Kernel selection and hyperparameters}\label{sec:kernels}
We work with two families of spectral measures.
For the synthetic GBS experiment in \Cref{sec:gbsnum} using the group $\zm$, the phases are drawn independently across modes. Each phase is zero with a fixed probability $p_0$ and otherwise follows the wrapped Gaussian density
\begin{equation}
  g_\sigma(\omega)=\frac{1}{\sqrt{2\pi\sigma^2}} \sum_{n\in\mathbb Z}\exp\!\left(-\frac{(\omega+2\pi n)^2}{2\sigma^2}\right), \quad \omega\in[-\pi,\pi).
\end{equation}
Here $\sigma$ is the standard deviation of the Gaussian before wrapping.
This formulation allows us to control the locality of the sampled frequency vectors, i.e., their number of nonzero components, by adjusting $p_0$ and the spread of the nonzero phases by adjusting $\sigma$.
The locality follows a binomial distribution $L\sim\operatorname{Binomial}\!\left(M,1-p_0\right)$. For a desired mean locality, set $p_0=1-\mathbb E[L]/M$.
Moreover, changing $p_0$ leaves the conditional distribution of nonzero frequencies unchanged.
This corresponds to the real-space product kernel
\begin{equation}
    k_{\sigma,p_0}(\bm{x},\bm{y}) =\prod_{j=1}^{M}\left[p_0+(1-p_0) e^{-\sigma^2(x_j-y_j)^2/2}\right],
\end{equation}
where  $\bm{x},\bm{y}\in\mathbb Z^M$.
The choice $p_0=0$ recovers the standard Gaussian kernel.

For the rest of the experiments, which use the finite group $\zmd$, we instead choose the spectral measure to target specific statistics of the data: it weights each frequency by how strongly it contributes to the single-mode means and the cross moments of the output. In the finite-group formulas below, $\bm\omega\in\mathbb Z_d^M$ labels the phases $2\pi\bm\omega/d$, and $\varphi_P(\bm\omega)$ denotes the characteristic function at those phases.
For the $j$th output mode, the mean of the count $X_j \bmod d$ can be written as a discrete Fourier expansion
\begin{equation}
  \begin{gathered}
    \Ex_Q[X_j \bmod d] = a_0+\sum_{r=1}^{d-1}a_r\,\Ex_Q\!\left[e^{2\pi \mathrm{i} rX_j/d}\right],\\
    a_r=\frac{1}{e^{-2\pi \mathrm{i} r/d}-1},\quad |a_r|=\frac{1}{2\sin(\pi r/d)},
  \end{gathered}
\end{equation}
where $a_0=(d-1)/2$ and the $a_r$ are the Fourier coefficients of the map $x\mapsto x \bmod d$ on $\mathbb Z_d$.
The magnitude $|a_r|$ determines how strongly an error in the characteristic function evaluated at $r$ can affect the reconstructed mean. Therefore we sample each nonzero frequency with probability proportional to this magnitude
\begin{equation}
p_{\sigma}(\bm{\omega}) = \prod_{j=1}^{M}q_{\sigma,d}(\omega_j),
\end{equation}
where
\begin{equation}\label{eq:pcov}
  \begin{gathered}
    q_{\sigma,d}(r)=\begin{cases}
      \displaystyle\frac{\sigma}{1+\sigma},&r=0,\\[6pt]
      \displaystyle\frac{1}{(1+\sigma)C_d\sin(\pi r/d)},&r=1,\ldots,d-1,
    \end{cases}\\
    C_d=\sum_{r=1}^{d-1}\frac{1}{\sin(\pi r/d)},
  \end{gathered}
\end{equation}
using $\sigma$ to control the expected number of these nonzero frequencies, as
\begin{equation}
  L\sim\operatorname{Binomial}\!\left(M,\frac1{1+\sigma}\right), \qquad \mathbb E[L]=\frac{M}{1+\sigma}.
\end{equation}

For a cross moment over distinct modes $j_1,\dots,j_k$, multiplying the single-mode expansions gives
\begin{equation}
  \begin{gathered}
    \Ex_Q\!\left[\prod_{l=1}^{k}(X_{j_l}\bmod d)\right]\\
    {}=\sum_{r_1,\dots,r_k=0}^{d-1} a_{r_1}\cdots a_{r_k}\, \Ex_Q\!\left[e^{2\pi\mathrm{i}\sum_{l=1}^{k} r_l X_{j_l}/d}\right].
  \end{gathered}
\end{equation}
Terms in which some $r_l=0$ use Fourier features on fewer than $k$ modes, so the genuinely $k$-mode contribution comes from the frequency vectors $\bm\omega$ with $\omega_{j_l}=r_l\neq0$ for $l=1,\dots,k$ and $\omega_j=0$ otherwise. For such $\bm\omega$, the product measure gives
\begin{equation}
  p_\sigma(\bm\omega)=\left(\frac{\sigma}{1+\sigma}\right)^{M}\left(\frac{2}{\sigma C_d}\right)^{k}|a_{r_1}\cdots a_{r_k}|.
\end{equation}
Among frequency vectors with the same locality $k$, the loss therefore weights each characteristic-function error by its influence on the corresponding cross moment, while $\sigma$ sets the relative weight of correlations of different orders.

\subsubsection*{Hyperparameters and training considerations}

We use the collision-free Fock state for BS tasks (\Cref{eq:cfstate})  and hot-start the GBS circuit from the empirical per-mode means. For the hot start, we initialize the first layer of squeezing as $r_i=\operatorname{arsinh}\sqrt{\bar n_i}$ for each mode $i$, where $\bar n_i$ is the per-mode empirical photon-number mean. All later squeezing parameters are set to zero, and the displacement and interferometer parameters are initialized randomly from a zero-mean normal distribution with standard deviation $0.1$ for the displacement and $0.5$ for the interferometer.

In each experiment, we embed the data in the smallest group that represents every outcome without identifying distinct values. For data bounded by $d-1$ in each mode, this is $\mathbb Z_d^M$; for example, $d=61$ for the Codon mRNA triplet-count data with at most $60$ counts per mode. For the synthetic GBS target with unbounded photon counts, it is $\mathbb Z^M$. This is a practical default when no experimental constraint fixes the group. The group nevertheless remains a free choice and can be treated as a further hyperparameter: a different order $d$, or a different group altogether, may be preferable, for instance to match the outcomes that a given hardware platform can resolve.

Standard techniques for choosing a kernel bandwidth, such as the median heuristic or averaging the loss over several fixed bandwidths~\cite{recio-armengol_train_2025}, are formulated in terms of the kernel length scale $\ell$ in data space. In contrast, we specify kernels through their spectral measures. For the wrapped Gaussian density, the two descriptions are related exactly: $g_\sigma$ corresponds to the real-space kernel $\exp(-\sigma^2(x-y)^2/2)$, so $\sigma=1/\ell$, and the median heuristic sets $\sigma$ to the inverse median distance between data points. For $p_0>0$, this fixes only $\sigma$, while $p_0$ is set by the desired locality. One can also use this value as the center of a sweep, train a model for each candidate bandwidth, and select the best one under a common evaluation loss.

\subsection{Learning synthetic Gaussian Boson Sampling data}\label{sec:gbsnum}

As a first benchmark, we test whether a GBS model can reproduce the correlations of a synthetic GBS target distribution. We generated $5{,}000$ training samples and a separate set of $5{,}000$ test samples from a $16$-mode GBS simulation using Piquasso~\cite{Kolarovszki_2025}. A randomly chosen $16\times 16$ symmetric adjacency matrix $A$ specifies the pure, zero-displacement Gaussian state
\begin{equation}
   \ket{\psi_A}=\det(I-c^2AA^\dagger)^{\frac{1}{4}} \exp\!\left(\frac{c}{2}\sum_{i,j}A_{ij}\, a_i^\dagger a_j^\dagger\right)\ket{\bm{0}},
\end{equation}
where $0<c<1/\sigma_{\max}(A)$. 

PNR measurements produce occupation vectors in $\mathbb{N}_{0}^M$, which we naturally embed in the additive group $\mathbb{Z}^M$. The corresponding dual group is $U(1)^M$, so the spectral measure of the \mmd involves continuous phase variables rather than frequencies restricted to a finite group. This allows the framework to treat the full integer-valued output space of GBS directly, without imposing an artificial finite-alphabet encoding. 

The corresponding generative model consists of three Gaussian layers, each applying displacement, a passive interferometer, single-mode squeezing, and a second passive interferometer, in that order. We optimize the \mmd objective on $\mathbb Z^{16}$ for $4{,}000$ steps. Each loss estimate used $2^{14}$ frequency vectors, with $\sigma=0.5$ and $p_0=0.875$, giving $\mathbb E[L]=2$ for $M=16$. 

\begin{figure*}[t]
  \centering

  \begin{minipage}[t]{0.50\linewidth}
    \centering
    \textbf{(a)}\par
    \includegraphics[width=\linewidth]{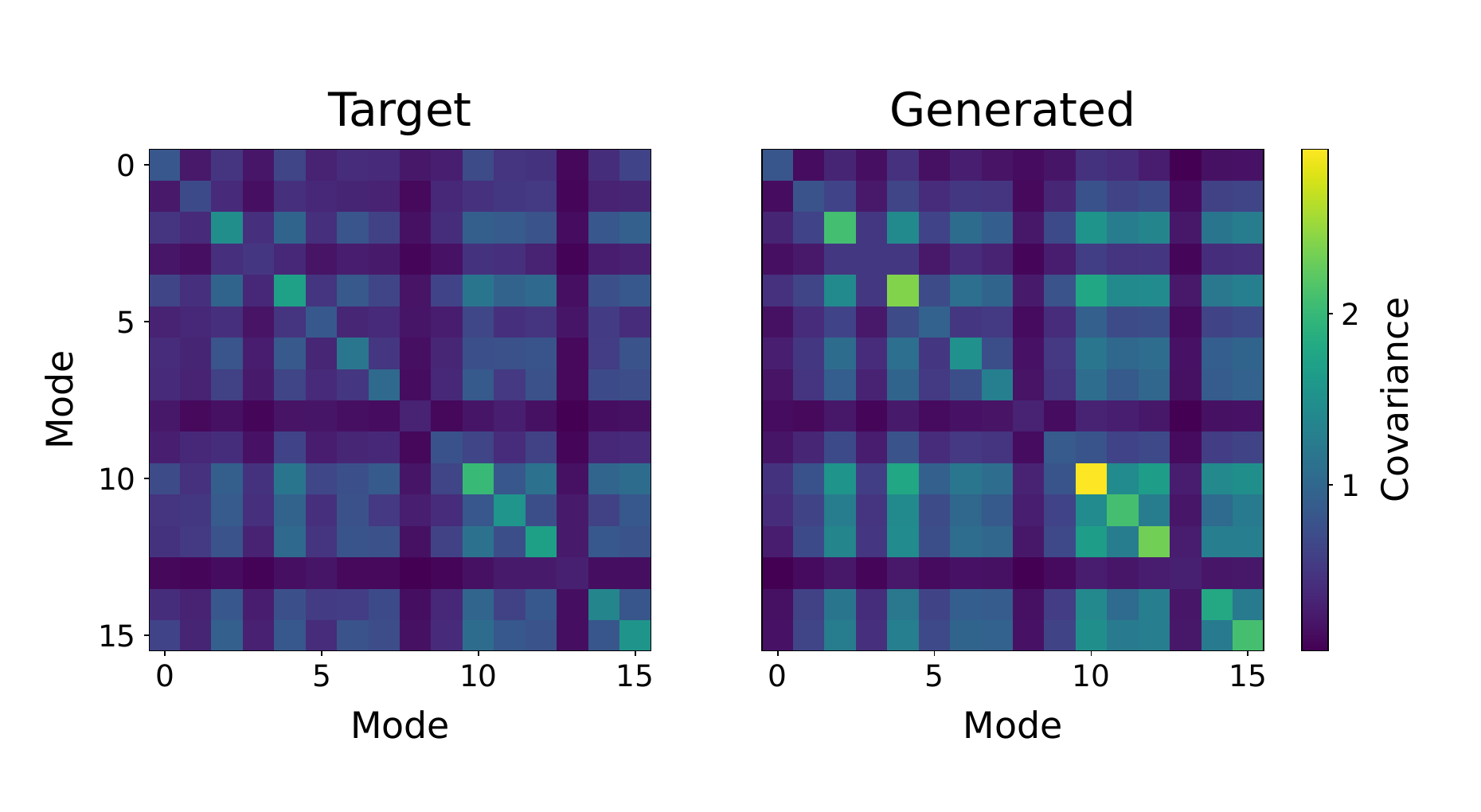}
  \end{minipage}\hfill
  \begin{minipage}[t]{0.50\linewidth}
    \centering
    \textbf{(b)}\par
    \includegraphics[width=\linewidth]{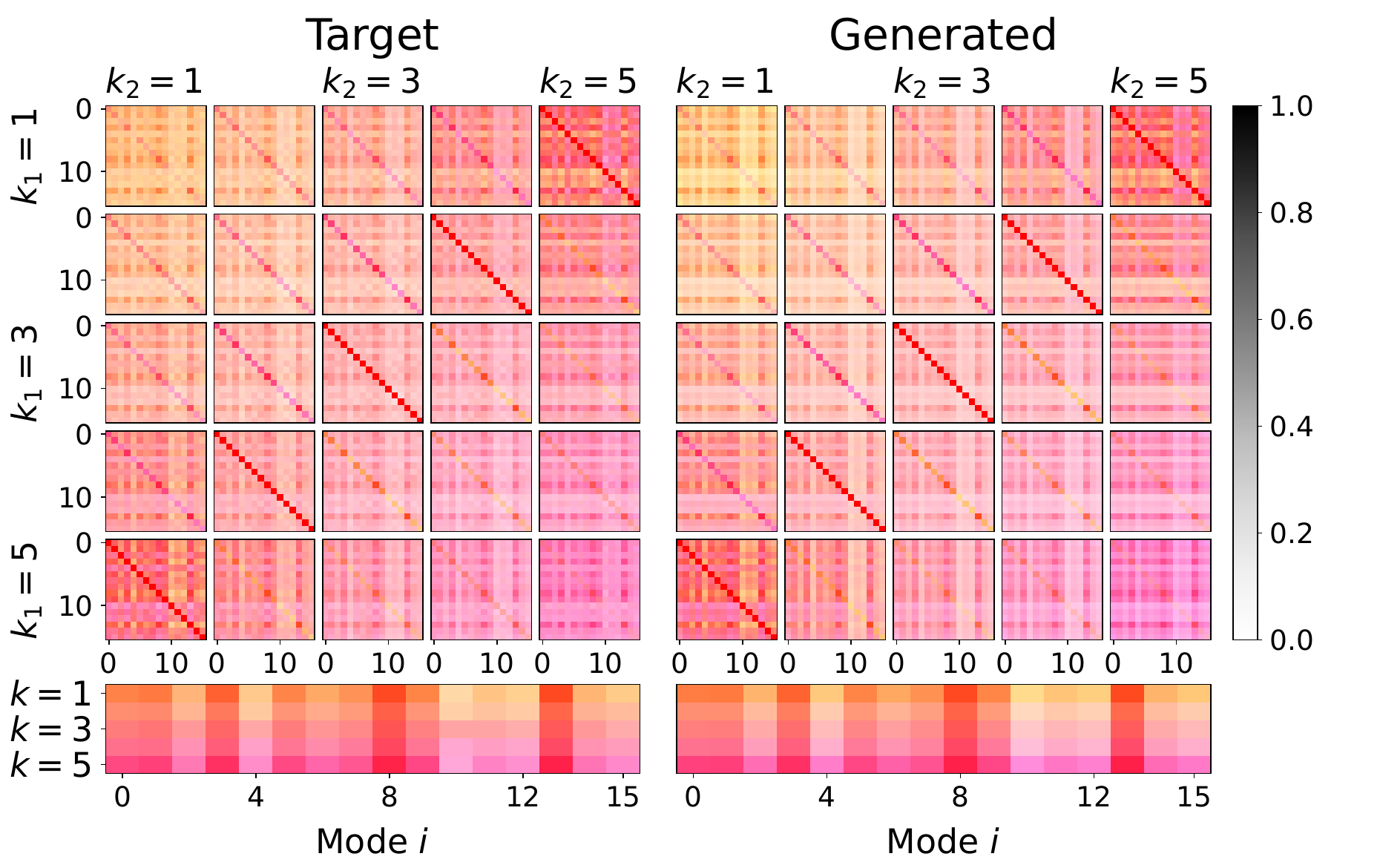}
  \end{minipage}

  \caption{Target (left) and trained model (right) for the synthetic $16$-mode GBS benchmark, trained on $G=\mathbb Z^{16}$ with the wrapped Gaussian spectral measure ($\sigma=0.5$, $p_0=0.875$).
    \textbf{(a)} Photon-count covariance $\operatorname{Cov}(X_j,X_l)$, where $X_j$ is the photon count in mode $j$.
    \textbf{(b)} Characteristic function evaluated at the phases $\omega=2\pi k/6$. The top grids show the two-mode moments $\mathbb E[e^{2\pi\mathrm i(k_1X_j+k_2X_l)/6}]$: the outer grid indexes the frequencies $k_1,k_2\in\{1,\ldots,5\}$ and each inner grid the modes $j,l\in\{0,\ldots,15\}$. Block $(k_1,k_2)$ is the transpose of block $(k_2,k_1)$, and its diagonal $j=l$ reduces to a one-mode moment at $k_1+k_2$, which equals $1$ when $k_1+k_2=6$. The bottom grid shows the one-mode moments $\mathbb E[e^{2\pi\mathrm i kX_j/6}]$. Hue encodes the complex phase and saturation the magnitude. The grayscale bar shows the magnitude scale.}
  \label{fig:gbsZ}
\end{figure*}

\Cref{fig:gbsZ} compares the trained model with the target. The model recovers the structure of the photon-count covariance matrix (\Cref{fig:gbsZ}(a)): it identifies the strongly fluctuating modes and the nearly uncorrelated ones, and it preserves the pattern of off-diagonal correlations. The magnitudes, however, are systematically overestimated. The one- and two-mode Fourier moments (\Cref{fig:gbsZ}(b)) agree closely in phase and magnitude, with the largest deviations in the conjugate blocks $(k_1,k_2)=(1,1)$ and $(5,5)$.
Since a single layer of the ansatz can already prepare any pure Gaussian state, the target lies within the model class, and this benchmark isolates trainability from expressivity.

\subsection{Eight-state vector Potts model}\label{sec:potts}
To show the flexibility of our framework in handling data that obey physical constraints, we trained our model to approximate the distribution produced by the eight-state vector Potts model. This model generalizes the Ising model by allowing each site to take values in $\mathbb{Z}_d$. We consider configurations $\bm{x}\in\mathbb{Z}_d^M$ with Hamiltonian
\begin{equation}
  H(\bm{x}) = -J\sum_{\langle i,j\rangle}\cos\!\left(\frac{2\pi}{d}(x_i-x_j)\right).
\end{equation}
Here $\langle i,j\rangle$ denotes nearest-neighbor bonds, each counted once. 

We generated the data with a single-site Metropolis algorithm targeting the Gibbs distribution $Q(\bm{x})=Z^{-1}e^{-H(\bm{x})/(k_BT)}$, where $Z$ is the partition function, with $J=1$ and $k_BT=1$. We considered a $10\times10$ square lattice with periodic boundary conditions and $d=8$ states per site; flattening each configuration gives a vector in $\mathbb{Z}_8^{100}$. Each update selects a site uniformly at random, proposes one of the other $d-1$ labels uniformly, and accepts it with probability $\min\{1,e^{-\Delta H/(k_BT)}\}$. 
Starting from a uniformly random configuration, we reserved the first $10{,}000$ steps for burn-in and then recorded a configuration every $500$ steps, giving $10{,}000$ training configurations. An independent set of $10{,}000$ configurations generated in the same way serves as the test set.

\begin{figure*}[t]
  \includegraphics[width=\linewidth]{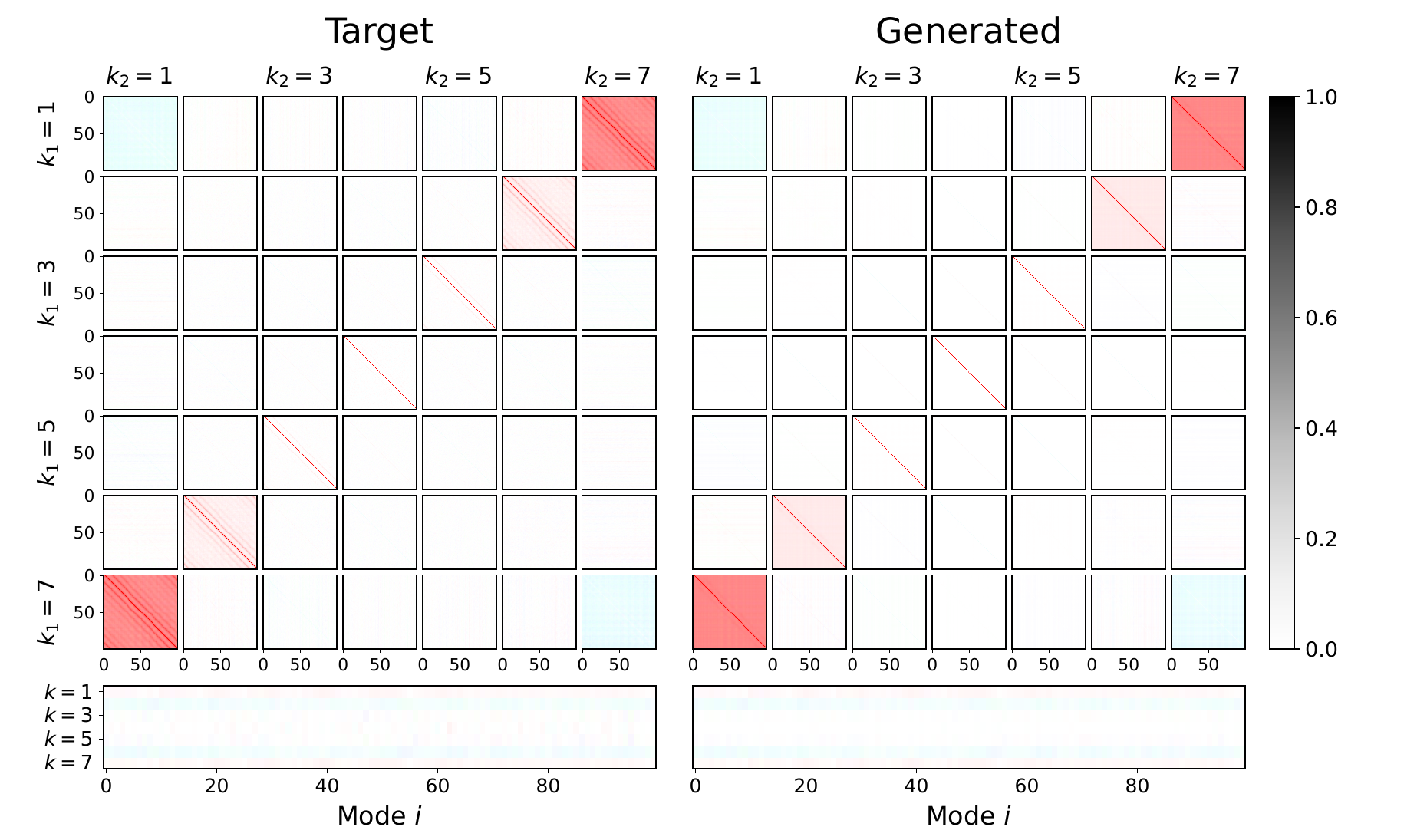}
  \caption{Fourier coefficients of the target (left) and the trained model (right) for the $8$-state vector Potts model on a $10\times10$ lattice. The generative model is a uniform mixture of eight shifted GBBMs on $G=\mathbb{Z}_8^{100}$, trained with the spectral measure of \Cref{eq:pcov} ($\sigma=36$, $\mathbb{E}[L]\approx2.7$). The top grids show the two-mode coefficients $\mathbb{E}[e^{2\pi\mathrm{i}(k_1X_j+k_2X_l)/8}]$: the outer grid indexes the frequencies $k_1,k_2\in\{1,\ldots,7\}$ and each inner grid the sites $j,l\in\{0,\ldots,99\}$, numbered row by row. The bottom grid shows the one-mode coefficients $\mathbb{E}[e^{2\pi\mathrm{i}kX_j/8}]$. For the exact target, the selection rule allows nonzero coefficients only in the blocks with $k_1+k_2=8$, whose diagonals $j=l$ equal $1$ trivially. All coefficients of the exact target are real, so the hue is red for positive and cyan for negative values; saturation encodes the magnitude, as given by the color bar.}
  \label{fig:potts-fourier}
\end{figure*}

Because $H$ depends only on differences between labels, $Q$ is invariant under global shifts. Applying the shift $\bm x\mapsto\bm x+r\bm1$, which adds $r\in\mathbb Z_d$ to every site, inside the characteristic function gives
\begin{equation}
  \varphi_Q(\bm{\omega}) = e^{2\pi\mathrm{i}\, r\sum_j\omega_j/d}\,\varphi_Q(\bm{\omega}),
\end{equation}
and taking $r=1$ yields the selection rule
\begin{equation}
  \varphi_Q(\bm{\omega})=0\qquad\text{unless}\qquad\sum_j\omega_j\equiv0\pmod{d}.
\end{equation}
In particular, every nontrivial one-mode coefficient vanishes, and a two-mode coefficient with frequencies $k_1$ and $k_2$ can be nonzero only if $k_1+k_2\equiv0\pmod d$, which produces the anti-diagonal structure in \Cref{fig:potts-fourier}. Since $H$ is also invariant under the reflection $\bm{x}\mapsto-\bm{x}$, we further have $\varphi_Q(\bm{\omega})=\varphi_Q(-\bm{\omega})=\overline{\varphi_Q(\bm{\omega})}$, so all Fourier coefficients of the target are real. For $S=10{,}000$ samples, coefficients that vanish under these rules have an independent-sample reference scale of $1/\sqrt{S}=0.01$.

A single GBBM cannot satisfy this selection rule. By \Cref{prop:gaussev}, the phase-shifter expectation value of any Gaussian state is the product of a finite determinant factor and an exponential, and therefore never vanishes. In particular, every one-mode coefficient $\operatorname{Tr}[\rho R(2\pi k\bm{e}_j/d)]$ with $k\neq0$ is nonzero, whereas the target requires all of them to vanish.

Instead, we use a classical mixture that can represent the symmetry: we draw $r\in\mathbb{Z}_d$ uniformly at random, sample $\bm{n}$ from a GBBM with state $\rho_r$, and output $\bm{n}+r\bm{1}\pmod d$. The resulting uniform mixture of $d$ shifted GBBMs has the characteristic function
\begin{equation}
  \varphi_{\mathrm{mix}}(\bm{\omega}) = \frac{1}{d} \sum_{r=0}^{d-1}e^{2\pi\mathrm{i}\, r\sum_j\omega_j/d}\, \varphi_{\rho_r}(\bm{\omega}).
\end{equation}
If all components share the same state, $\rho_r=\rho$, the sum over $r$ vanishes whenever $\sum_j\omega_j\not\equiv0\pmod d$, so the mixture satisfies the selection rule exactly for every $\rho$. Here we parametrize the $d$ components independently, so the selection rule is not imposed exactly but must be learned from the data; we also sampled frequencies during training without imposing the sum constraint.

We trained the eight-component mixture for $80{,}000$ steps with three Gaussian layers per component on the $10{,}000$ training configurations. The loss used the spectral measure of \Cref{eq:pcov} with $\sigma=36$, corresponding to an expected locality of $\mathbb{E}[L]\approx2.7$, and each loss estimate used $2^{16}$ sampled frequencies. Because the characteristic function of the mixture is a weighted sum of those of its components, the loss and its gradients are evaluated with \Cref{prop:gaussev} exactly as for a single GBBM, so the estimator and training procedure remain unchanged.

\Cref{fig:potts-fourier} compares the Fourier coefficients of the target and the trained model. The plotted coefficients approximately follow the selection rule: large two-mode coefficients appear only in the blocks with $k_1+k_2\equiv0\pmod 8$, and the one-mode coefficients are close to zero. Within these blocks, however, the target shows a banded structure, with the strongest correlations at the offsets of neighboring lattice sites, whereas the model assigns nearly uniform correlations to all pairs of sites. The mixture therefore captures the overall strength of the correlations but not their decay with lattice distance.

\subsection{Codon mRNA triplet-count dataset}
Shifting our attention to the Fock-state boson sampler, we try to reproduce a transcript triplet-count distribution constructed from real genetic data. A codon is a group of three nucleotides; during protein synthesis, it specifies the next amino acid or signals the end of the protein. Of the $4^{3} = 64$ possible codons, $61$ specify amino acids, and three signal the end of translation in the standard genetic code~\cite{anonymousXXXXgenetic}.

A window of $3N$ nucleotides can be summarized by the counts of its $N$ nonoverlapping triplets: a vector of $64$ nonnegative integers summing to $N$. Measuring $N$ photons across $64$ modes yields an object of exactly the same kind. The sampler therefore places all of its probability on valid count configurations by construction, and every sample is a possible triplet composition. Codons that specify the same amino acid are called synonymous, and their relative frequencies can vary both among genes within a species and across species~\cite{labella2019variation}. The learning task is to reproduce the empirical distribution of transcript triplet counts over the $\binom{N + 63}{63}$ possible count vectors.

We train the model on a subset of GENCODE human transcript sequences \cite{gencodeHuman50}. The processed dataset comprises $10{,}000$ overlapping windows from four genes. We use $180$-nucleotide windows with a stride of $3$ from the full transcript start, including untranslated regions and without alignment to the coding-sequence reading frame. The resulting vectors therefore represent transcript triplet counts rather than exclusively translated codon compositions. Counting the $60$ triplets in each window produces a vector $\bm{x}\in\mathbb{N}_0^{64}$ satisfying $\sum_{i=1}^{64}x_i=60$.

The generative model is a $64$-mode BS passive interferometer with $60$ particles initialized in the standard collision-free state. The interferometer uses a rectangular mesh of $64$ layers, alternating between $32$ beam splitters coupling mode pairs $(1,2),\ldots,(63,64)$ and $31$ coupling $(2,3),\ldots,(62,63)$, each with a trainable mixing angle and phase, together with $64$ additional single-mode input phase shifts, which leave the output probabilities unchanged, giving $2{,}016$ beam splitters and $4{,}096$ real circuit parameters in total. Its beam splitter and phase-shifter parameters are optimized over $8{,}000$ training vectors for $2{,}000$ steps.

\begin{figure*}[t]
  \centering
  \includegraphics[width=1\linewidth]{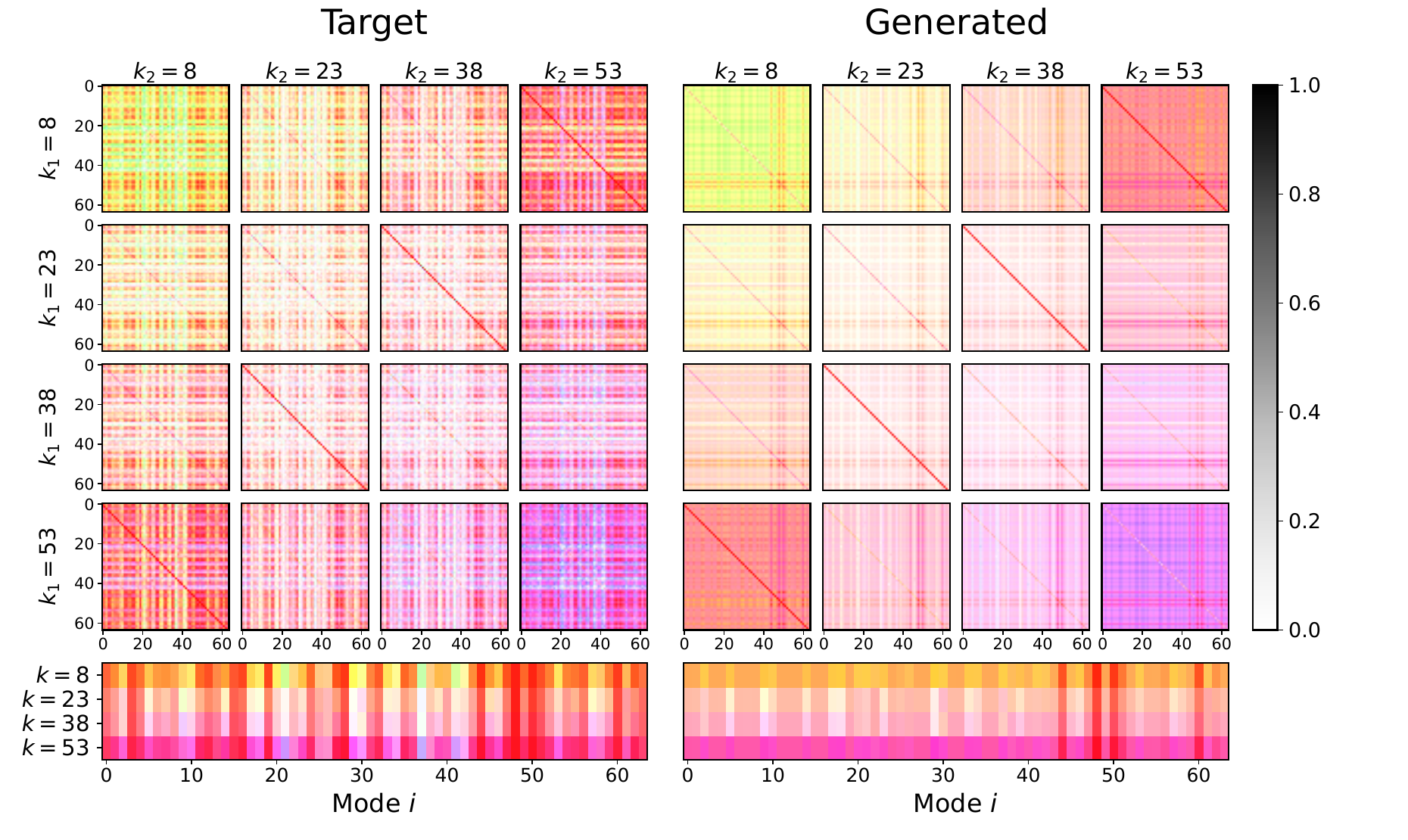}
  \caption{Fourier coefficients of the target (left) and the trained model (right) for the transcript triplet-count dataset. The model is a $64$-mode BS interferometer with $60$ photons, trained on $G=\mathbb{Z}_{61}^{64}$ with the spectral measure of \Cref{eq:pcov} ($\sigma=31$, $\mathbb{E}[L]=2$). For readability, only four of the $60$ nonzero frequencies are shown, $S=\{8,23,38,53\}$, which are nearly equally spaced around the phase circle and form the conjugate pairs $8+53=23+38=61$. The top grids show the two-mode coefficients $\mathbb{E}[e^{2\pi\mathrm{i}(k_1X_j+k_2X_l)/61}]$: the outer grid indexes the frequencies $k_1,k_2\in S$ and each inner grid the modes $j,l\in\{0,\ldots,63\}$, one per triplet. Block $(k_1,k_2)$ is the transpose of block $(k_2,k_1)$, and its diagonal $j=l$ reduces to a one-mode coefficient at $k_1+k_2$, which equals $1$ for the conjugate pairs. The bottom grid shows the one-mode coefficients $\mathbb{E}[e^{2\pi\mathrm{i}kX_j/61}]$ for $k\in S$. Hue encodes the complex phase and saturation the magnitude. The grayscale bar shows the magnitude scale.}
  \label{fig:codon}
\end{figure*}

The \mmd objective is specified by $G=\mathbb{Z}_{61}^{64}$ and by the frequency distribution of \Cref{eq:pcov} with $\sigma=31$, corresponding to an expected locality of $\mathbb{E}[L]=2$. Each training step uses $2^{14}$ sampled frequencies in four batches. The frequencies within each batch share $4{,}096$ random sign vectors for the Glynn estimator of the model's characteristic function. \Cref{fig:codon} compares selected Fourier features of the final model and the training data. Every model sample has the required total of 60 by construction.
 
\subsection{Compression and binary-encoding comparison} \label{sec:compression}

To test whether there is any advantage in keeping the data in its integer form instead of preprocessing it into binary tuples which are then used to train a binary model, we use the UCI Splice-junction Gene Sequences dataset \cite{noordewier1991training}. After excluding the 15 sequences containing ambiguous bases, we use $2{,}000$ of the remaining length-$60$ sequences for training and $1{,}175$ for testing. Each nucleotide is mapped to an integer: Adenine $\mapsto 0$, Cytosine $\mapsto 1$, Guanine $\mapsto 2$, and Thymine $\mapsto 3$. We use Gray encoding to create a corresponding $120$-bit binary dataset: Adenine $\mapsto 00$, Cytosine $\mapsto 01$, Guanine $\mapsto 11$, and Thymine $\mapsto 10$.

We train two GBS models, one with $60$ modes for the original encoding and one with $120$ modes for the binary encoding. Both use three Gaussian layers, with the same layer composition as in previous experiments. Both models are trained on the $2{,}000$ sequences for $10{,}000$ steps. The \mmd losses are specified on $G=\mathbb{Z}_4^{60}$ and $G=\mathbb{Z}_2^{120}$, respectively, using the frequency distribution of \Cref{eq:pcov} with $\sigma=29$ and $\sigma=59$, so that both models have an expected locality of $\mathbb{E}[L]=2$. Each training step uses $2^{16}$ sampled frequencies.

The \mmd for each model is defined over different groups, and the probability distributions use different $\sigma$, which means they correspond to different kernels and cannot be compared directly. To enable a direct comparison, we decode the binary model into $d=4$ levels and evaluate it on a kernel defined for $\mathbb{Z}_4^{60}$. We choose this instead of mapping the integer model into a binary one because the dataset we want to learn is naturally non-binary.

To decode the binary model, we apply the inverse Gray map to each pair of output bits, so that the four-symbol Fourier features are linear combinations of parity expectations of the binary model. With this decoding, we evaluate both trained models on the held-out sequences using an \mmd specified by $\mathbb{Z}_4^{60}$ and a common evaluation kernel with independent coordinates and truncated wrapped Gaussian weights
\begin{equation}\label{eq:genes-evaluation-spectrum}
  \begin{gathered}
    p_{\mathrm{ev}}(\omega)=\frac{1}{Z} \sum_{l=-4}^{4}\exp\!\left( -\frac{[2\pi(\omega+4l)/4]^2}{2\sigma_{\mathrm{ev}}^2} \right),\\
    \omega\in\{0,1,2,3\}.
  \end{gathered}
\end{equation}
Here $\omega$ is a frequency index and $Z$ normalizes the four weights. The evaluation bandwidth $\sigma_{\mathrm{ev}}$ is the Gaussian width in phase-frequency space and is distinct from the training parameters $29$ and $59$ in \Cref{eq:pcov}. For each column of \Cref{tab:genes-common-kernel-mmd}, we choose one bandwidth for both models by numerically solving
\begin{equation}
  60[1-p_{\mathrm{ev}}(0)]=\lambda, \qquad L\sim\operatorname{Binomial}\!\left(60,\frac{\lambda}{60}\right), \label{eq:genes-evaluation-locality}
\end{equation}
where $\lambda=\mathbb{E}[L]$ and $L$ counts active gene coordinates, each corresponding to two modes of the binary model. We use expected localities of $2$, $2.5$, and $3$.

Gray encoding doubled the mode count and gave a higher test \mmd at all three evaluated localities (\Cref{tab:genes-common-kernel-mmd}).

\begin{table}[ht]
  \caption{Test \mmd for the native non-binary and decoded binary models on $\mathbb{Z}_4^{60}$. At each expected locality $\mathbb{E}[L]$ shown, both models are evaluated with the same evaluation kernel from \Cref{eq:genes-evaluation-spectrum}.}
  \label{tab:genes-common-kernel-mmd}
  \centering
  \begin{tabular}{lccc}
    \hline
    Model & $\mathbb{E}[L]=2$ & $\mathbb{E}[L]=2.5$ & $\mathbb{E}[L]=3$ \\
    \hline
    Native & 0.0014 & 0.0014 & 0.0013 \\
    Binary (decoded) & 0.0035 & 0.0030 & 0.0025 \\
    \hline
  \end{tabular}
\end{table}

\subsection{GBS large-scale demonstration}\label{sec:cifar10}
As a final demonstration of our bosonic framework, we stress-test the scalability of training with data supported over $1{,}024$ modes. The CIFAR-10 dataset~\cite{krizhevsky2009learning} is a standard machine learning benchmark, consisting of images with a resolution of $32\times 32$ pixels, distributed evenly across $10$ image categories.
The data are preprocessed to construct two training sets with different discretizations. We first convert the color data to grayscale, then discretize each pixel value into $4$ or $8$ levels. We use $10{,}000$ training images from each processed dataset, represented by $1{,}024$-dimensional vectors $\bm{x}\in\{0,\ldots,d-1\}^{1024}$ for $d=4$ and $8$, respectively.

\begin{figure}
  \centering
  \includegraphics[width=\linewidth]{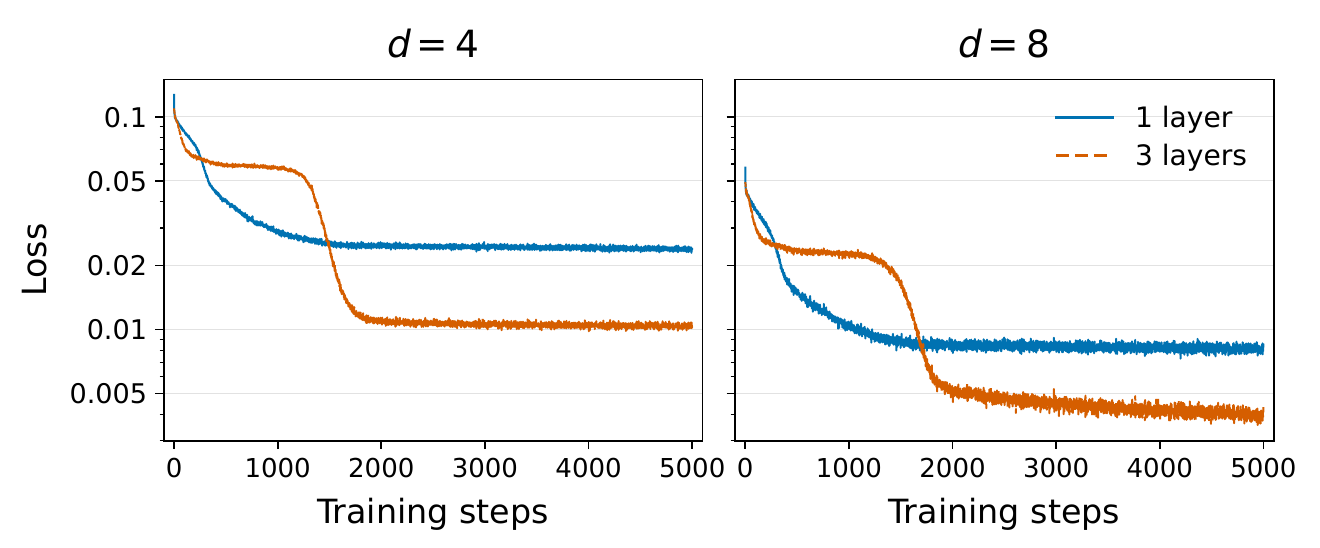}
  \caption{Training loss plots for the CIFAR-10 dataset in its $4$- and $8$-level discretizations, using one and three Gaussian layers. The \mmd loss is defined on $G=\mathbb{Z}_d^{1024}$, with $d=4$ or $8$, using the frequency distribution of \Cref{eq:pcov} with $\mathbb{E}[L]=2$ for all training runs.}
  \label{fig:scaling}
\end{figure}

For both the $4$- and $8$-level discretizations, we train GBS models with one and three Gaussian layers on $1{,}024$ modes (\Cref{fig:scaling}). 
Each Gaussian layer uses the same structure as before. With $1{,}048{,}576$ settings in each of the two interferometers, $1{,}024$ squeezing parameters and $1{,}024$ real displacement amplitudes per layer, this parametrization contains $2{,}099{,}200$ real parameters for one Gaussian layer and $6{,}297{,}600$ for three. Each model is trained on the corresponding $10{,}000$ samples for $5{,}000$ steps. The \mmd objective is defined on $G=\mathbb{Z}_d^{1024}$, with $d=4$ or $8$, using the moment-weighted distribution of \Cref{eq:pcov} with $\sigma=511$, giving $\mathbb{E}[L]=2$. Each training step uses $2^{14}$ sampled frequencies.
\Cref{fig:scaling} shows the decrease in training \mmd for all four models.

\subsection{Experimental feasibility of the trained models}\label{sec:feas}
\subsubsection*{Feasibility of displacements and squeezings}
The displacements needed to implement the model are shown in \Cref{tab:gbs-photon-contributions} through their contributions to the photon number. Similarly, squeezings are shown in \Cref{tab:gbs-photon-contributions} through their contributions, but also in \Cref{tab:gbs-peak-squeezing} as the peak single-mode squeezing needed. The largest coherent displacement contribution in any one mode is $100{.}5$ photons, reached by the $8$-level, $3$-layer CIFAR-10 model. This displacement is achievable within demonstrated experimental capabilities; Ref.~\cite{bruno_displacement_2013} displaced a single optical mode to almost $1{,}000$ photons.

\Cref{tab:gbs-peak-squeezing} compares the original trained circuits with an equivalent preparation using one layer of single-mode squeezers, a passive interferometer, and output displacements. In the one-layer preparation, three states exceed the maximum source squeezing reported for Jiuzhang~4.0~\cite{liu_robust_2025}. They are the native $d=4$ genes model in \Cref{sec:compression} ($17.2\,\mathrm{dB}$), the vector Potts component with cyclic shift $3$ in \Cref{sec:potts} ($21.4\,\mathrm{dB}$), and the $3$-layer, $8$-level CIFAR-10 model in \Cref{sec:cifar10} ($17.9\,\mathrm{dB}$). In the original circuits, only the last exceeds that benchmark ($17.3\,\mathrm{dB}$).

Before optical losses, the mean total photon number per sample is about $13$ for synthetic GBS, $241$ for the vector Potts mixture, $303$ and $542$ for the binary and native genes models, respectively, and $2{,}032$--$11{,}180$ for CIFAR-10 (\Cref{tab:gbs-photon-contributions}). For both CIFAR-10 discretizations, the three-layer checkpoint has a lower mean photon number than the one-layer checkpoint. Jiuzhang~4.0 averaged $2{,}613$ threshold clicks at its highest pump setting~\cite{liu_robust_2025}, which is of the same order as the lowest CIFAR-10 mean. However, we note that the CIFAR-10 dataset was used to demonstrate how classical training would scale to a larger system and is not intended to represent actual experimental capabilities.

\begin{table*}[t]
  \caption{Displacement and squeezing contributions to the mean photon number at the final training checkpoints. The last row of each block gives the mean photon number per mode, $N_{\mathrm{tot}}/M$, where $N_{\mathrm{tot}}=N_{\mathrm{disp}}+N_{\mathrm{sq}}$ is the total mean photon number and $M$ is the number of modes. Each vector Potts component is labeled by its cyclic shift $r\in\{0,\ldots,7\}$.}
  \label{tab:gbs-photon-contributions}
  \centering
  \small
  \setlength{\tabcolsep}{3pt}
  \begin{tabular*}{\linewidth}{@{\extracolsep{\fill}}lrrrrrrr@{}}
    \toprule
    & Synthetic & \multicolumn{2}{c}{Genes} & \multicolumn{2}{c}{CIFAR-10 ($d=4$)} & \multicolumn{2}{c}{CIFAR-10 ($d=8$)} \\
    \cmidrule(lr){3-4}\cmidrule(lr){5-6}\cmidrule(l){7-8}
    & GBS & Native & Binary & 1 layer & 3 layers & 1 layer & 3 layers \\
    \midrule
    $N_{\mathrm{disp}}$                   & 7.403 & 373.411 & 147.271 & 3448.631 & 1191.706 & 7304.530 & 3896.030 \\
    $N_{\mathrm{sq}}$                     & 5.290 & 168.182 & 155.927 & 1633.205 & 840.713 & 3875.618 & 1990.571 \\
    $N_{\mathrm{tot}}/M$                  & 0.793 & 9.027 & 2.527 & 4.963 & 1.985 & 10.918 & 5.749 \\
    \bottomrule
  \end{tabular*}

  \medskip
  \begin{tabular*}{\linewidth}{@{\extracolsep{\fill}}lrrrrrrrr@{}}
    \toprule
    Vector Potts shift & 0 & 1 & 2 & 3 & 4 & 5 & 6 & 7 \\
    \midrule
    $N_{\mathrm{disp}}$                 & 128.32 & 121.22 & 146.47 & 219.59 & 110.08 & 101.56 & 103.20 & 124.86 \\
    $N_{\mathrm{sq}}$                   &  27.10 &  19.14 &  20.80 & 720.60 &  16.81 &  15.84 &  23.08 &  27.62 \\
    $N_{\mathrm{tot}}/M$                &  1.554 &  1.404 &  1.673 &  9.402 &  1.269 &  1.174 &  1.263 &  1.525 \\
    \bottomrule
  \end{tabular*}
\end{table*}

\begin{table*}[t]
  \caption{Peak single-mode squeezing in dB for the final models. In each block, the first row gives the strongest individual gate across all modes and trained layers. The second gives the strongest input squeezer when each mode is squeezed once before the passive interferometer. Bold entries exceed the largest calibrated input squeezing reported for Jiuzhang~4.0, $r=1.8$, equivalent to $15.6\,\mathrm{dB}$ of ideal squeezing~\cite{liu_robust_2025}.}
  \label{tab:gbs-peak-squeezing}
  \centering
  \small
  \setlength{\tabcolsep}{3pt}
  \begin{tabular*}{\linewidth}{@{\extracolsep{\fill}}lrrrrrrr@{}}
    \toprule
    & Synthetic & \multicolumn{2}{c}{Genes} & \multicolumn{2}{c}{CIFAR-10 ($d=4$)} & \multicolumn{2}{c}{CIFAR-10 ($d=8$)} \\
    \cmidrule(lr){3-4}\cmidrule(lr){5-6}\cmidrule(l){7-8}
    & GBS & Native & Binary & 1 layer & 3 layers & 1 layer & 3 layers \\
    \midrule
    Peak gate        & 10.05 & 11.20 & 7.69 & 12.50 & 13.80 & 15.28 & \textbf{17.34} \\
    One-layer source & 12.56 & \textbf{17.19} & 10.58 & 12.50 & 12.05 & 15.28 & \textbf{17.88} \\
    \bottomrule
  \end{tabular*}

  \medskip
  \begin{tabular*}{\linewidth}{@{\extracolsep{\fill}}lrrrrrrrr@{}}
    \toprule
    Vector Potts shift & 0 & 1 & 2 & 3 & 4 & 5 & 6 & 7 \\
    \midrule
    Peak gate        & 10.32 & 10.14 & 10.12 & 13.95 & 9.87 & 9.76 & 9.83 & 10.21 \\
    One-layer source & 6.67 & 5.00 & 6.27 & \textbf{21.41} & 5.51 & 5.33 & 6.27 & 6.29 \\
    \bottomrule
  \end{tabular*}
\end{table*}

\subsubsection*{Model-device discrepancy}
Our models assume ideal devices, whereas real devices suffer from imperfections such as photon loss and detector inefficiency. For the Fock-state models, under uniform independent loss in an otherwise ideal device, the ideal distribution can be recovered by postselecting on events in which all photons are detected. The success probability is the single-photon transmission and detection probability raised to the input photon number. For the Gaussian models, a more scalable option is to include a calibrated noise model directly in training, since common noise processes such as loss preserve Gaussianity and thus remain compatible with \Cref{prop:gaussev}. We leave such noise-aware training to future work.

\subsubsection*{Finite-sample training and evaluation}
\begin{figure*}[t]
  \centering
  \includegraphics[width=1\linewidth]{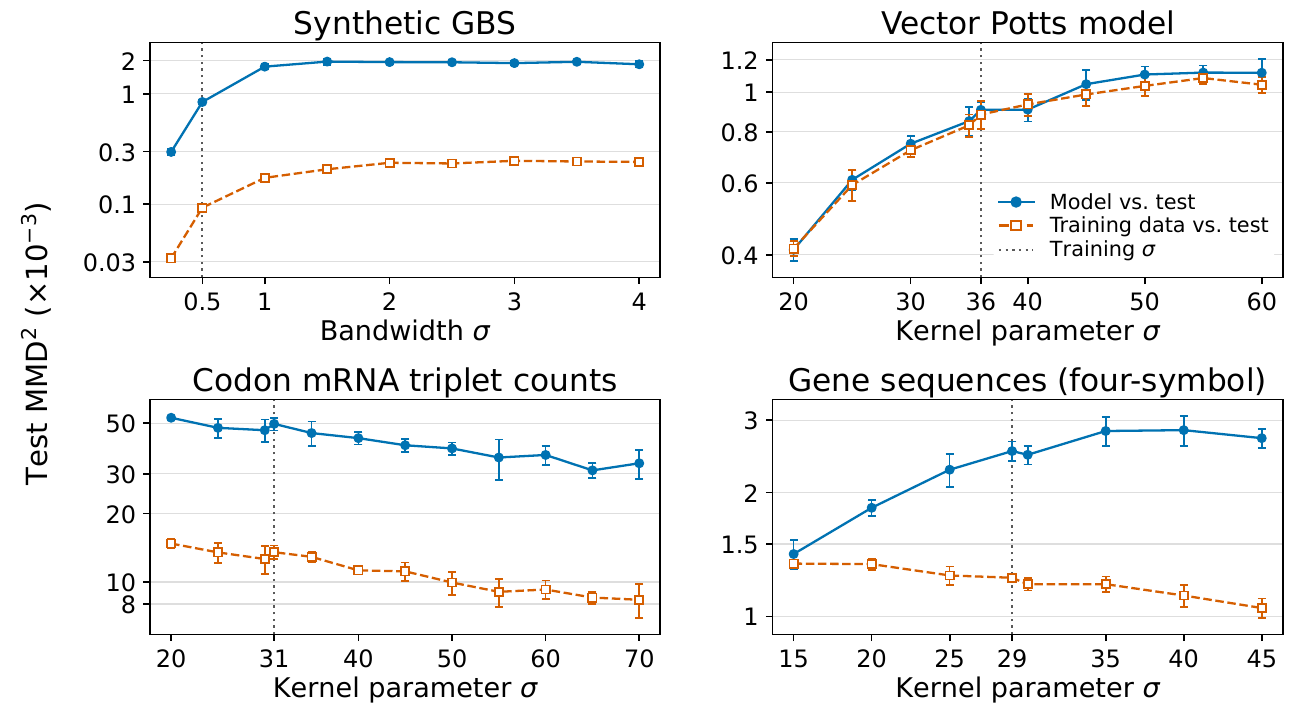}
  \caption{Test-set \mmd for the four models shown across their respective training kernel families. Blue circles compare the trained model with the test samples. Orange squares compare the training samples with the same test samples and serve as an empirical baseline. For synthetic GBS, $\sigma$ is the bandwidth of the wrapped Gaussian spectral measure at fixed $p_0=0.875$. For the vector Potts model, transcript triplet counts, and four-symbol gene sequences, $\sigma$ is the spectral measure parameter in \Cref{eq:pcov}. For transcript triplet counts, the model score excludes self-pairs of test rows, while the empirical baseline includes them. Vertical dotted lines mark the values used in training. Points show the mean, and error bars one standard deviation, over five Monte Carlo evaluations with independently sampled frequencies (and Glynn sign vectors for transcript triplet counts) and fixed data and model parameters.}
  \label{fig:overfitting}
\end{figure*}

We evaluate the targets from finite samples, so even a perfect model can have a nonzero test-set discrepancy. To put this discrepancy in context, we compare the \mmd between the trained models and the test samples with the \mmd between the training and test samples (\Cref{fig:overfitting}). For the Gaussian models, reproducing the empirical training distribution would give the baseline discrepancy. The vector Potts model lies on the baseline within the plotted Monte Carlo variation at the evaluated kernel parameters, despite the differences in individual correlations in \Cref{fig:potts-fourier}. For the other three datasets, the models remain above it at the training kernel: by a factor of about $9$ for synthetic GBS data, about $4$ for the Codon mRNA, data and about $2$ for the gene sequences dataset. These gaps persist at the evaluated kernel parameters, except for the gene sequences, where the error bars overlap at the highest evaluated locality. Incomplete optimization could contribute to these discrepancies, as could limited model capacity for targets outside the model class.

\section{Conclusion and outlook}\label{sec:discussion}

In this work, we generalized the binary framework for training QCBMs to non-binary distributions by using the spectral representation to express the \mmd in terms of characteristic functions of the target and model distributions. This way, the \mmd becomes the expectation value of the squared modulus of the difference between these characteristic functions, allowing efficient estimation via a randomized algorithm.  We showed that when training bosonic Born machines, obtaining the characteristic functions translates directly to evaluating the expectation value of phase shifters. For GBS, we derived a closed-form expression for calculating these expectation values exactly, and for BS, existing algorithms already let us approximate them efficiently, showing that we can train bosonic interferometers using the \mmd to approximate non-binary distributions.

This approach not only lets us train on non-binary data but also shows that we can choose kernels directly in the spectral domain via a probability distribution that uniquely specifies them. This provides flexibility during training, as the expression for the loss is not tied to a specific kernel. There is also flexibility in the group in which the data are embedded, i.e., it can be chosen for each instance to better match the data or the hardware on which it will be deployed.

In our numerical experiments, we validated our techniques and their implementation on bosonic models by training a GBS interferometer to approximate synthetic GBS data, thus demonstrating trainability by learning a distribution in its model class. We showed how the flexibility to choose the group and kernel lets us tailor training to a variety of instances, aiming to reproduce their specific constraints and structures. We showed how our framework can accommodate a variety of system sizes by training a $1{,}024$-mode system with more than six million parameters. Finally, binarizing the gene sequences doubled the number of modes and increased the test \mmd at the three evaluated localities.

Looking ahead, several directions merit further investigation. 
The first concerns expressivity. In the vector Potts experiment, the model approximately reproduced the observed selection pattern but captured fine-grained structure less accurately. Characterizing the expressivity of bosonic and, more generally, non-binary generative models would clarify which classes of distributions they are suited to learn, and how much the uniform mixture of shifted GBBMs adds over a single model. The second concerns the flexibility of the framework. We chose the kernel, the group, and the hyperparameters heuristically, and a systematic way of selecting them for a given dataset remains to be found. Moreover, our derivation relies on the harmonic analysis of translation-invariant kernels, and relaxing this condition could benefit expressivity and trainability.
The third concerns the prospects for quantum advantage in the deployment phase. Recent works have shown that models trained with the \mmd can, in certain regimes, be spoofed by efficient classical samplers that reproduce the moments used during training~\cite{crognaletti_train_2026,kurkin_towards_2026}, while hardness cannot be ruled out in general, e.g., for generalized losses or stronger notions of closeness. Moreover, a broader discussion of what classically computable quantities reveal about quantum models is given in Ref.~\cite{dunjko_benchmarking_2026}. How such spoofing strategies extend to the integer-valued outcomes and spectral kernels considered here remains open.

\section{Acknowledgements}

MO acknowledges support from the European Union's Horizon Europe research and innovation program under EPIQUE Project GA No.~101135288.
MO and JPRP acknowledge support from the QuantERA project TouQan, financed by the National Science Centre, Poland (No.~2023/05/Y/ST2/00140, ERA-NET Cofund QuantERA II), and from the C4QEC project.
The C4QEC project is carried out within the International Research Agendas programme of the Foundation for Polish Science co-financed by the European Union.
ZK, BB and ZZ acknowledge the support of the Hungarian National Research, Development and Innovation Office (NKFIH) through the KDP-2023 funding scheme and the Quantum Information National Laboratory of Hungary.
ZZ acknowledges funding from the Research Council of Finland through the Finnish Quantum Flagship project 358878.
The authors also acknowledge the computational resources provided by the Wigner Scientific Computational Laboratory (WSCLAB).
\appendix
\renewcommand*{\theHequation}{\Alph{section}.\arabic{equation}}

\section{Spectral \texorpdfstring{\mmd}{MMD²} on locally compact abelian groups}
\label{app:lca_spectral_mmd}
This appendix proves \Cref{st:specmmd}, records the Fourier-density convention for integer-valued outcomes, and recovers the binary loss. The harmonic-analysis and kernel-embedding ingredients are standard~\cite{fukumizu_characteristic_2008,sriperumbudur_hilbert_2010}.

\subsection{General spectral representation}\label{app:lca_spectral_proof}
A locally compact abelian group is a commutative group with a Hausdorff topology for which addition and inversion are continuous, and every point has a compact neighborhood. Its Pontryagin dual $\widehat G$ consists of its continuous unit-modulus characters, with pointwise multiplication. This includes both $\mathbb Z^M$, whose dual is $\mathbb T^M=U(1)^M$, and the finite groups $\mathbb Z_d^M$.

\begin{proof}[Proof of \Cref{st:specmmd}]
Bochner's theorem gives a unique finite positive regular Borel measure $\mu$ satisfying \Cref{eq:bochner_general}. Evaluating at $\bm z=\bm0$ gives $\mu(\widehat G)=\kappa(\bm0)=1$. Positive definiteness gives $|\kappa(\bm z)|\leq1$, so the kernel is bounded, and the mean embeddings exist. Since $|\chi|=1$ and $\mu$ is finite, Fubini's theorem allows us to interchange the expectations and the spectral integral. Independence gives
\begin{align}
  \mathbb E_{\bm x,\bm x'\sim P}[k(\bm x,\bm x')] &=\int_{\widehat G}|\varphi_P(\chi)|^2\,\mathrm d\mu(\chi),\\
  \mathbb E_{\bm x\sim P,\,\bm y\sim Q}[k(\bm x,\bm y)] &=\int_{\widehat G}\varphi_P(\chi)\overline{\varphi_Q(\chi)}\,\mathrm d\mu(\chi).
\end{align}
The analogous identity holds for $Q$. Substitution into \Cref{eq:mmd_kernel_expectations} proves \Cref{eq:mmdev}.
\end{proof}

\subsection{Fourier density for integer-valued outcomes}\label{app:integer_spectral_proof}
When $\kappa$ is absolutely summable, meaning $\kappa\in\ell^1(\mathbb Z^M)$ or equivalently $\sum_{\bm n\in\mathbb Z^M}|\kappa(\bm n)|<\infty$, the spectral measure has the nonnegative density
\begin{equation}
  \widehat\kappa(\bm\omega) =\frac1{(2\pi)^M}\sum_{\bm n\in\mathbb Z^M} \kappa(\bm n)e^{-i\bm n\cdot\bm\omega}, \qquad\mathrm d\mu(\bm\omega) =\widehat\kappa(\bm\omega)\,\mathrm d\bm\omega. \label{eq:spectral_density_integer}
\end{equation}
Here $\mathrm d\bm\omega$ is the ordinary Lebesgue measure; the factor $(2\pi)^{-M}$ is included in the density. The series converges absolutely and uniformly. The general measure formulation also allows point masses and lower-dimensional components. This matters for the integer-count kernel in \Cref{sec:kernels} with $p_0>0$, whose spectral measure has an atom at zero.

For either group, full spectral support is sufficient for characteristicness. If the MMD vanishes, the continuous Fourier-feature difference vanishes on the support of $\mu$, hence everywhere when that support is full. Uniqueness of the Fourier transform of probability measures then gives $P=Q$. This sufficient condition does not require a strictly positive density: the measure may also contain atoms.

\subsection{Spectral representation on binary data}\label{app:binary}
To recover the \mmd expression for binary data, we first note that they belong to the group $G=\mathbb{Z}^M_2$. Setting $d=2$ in \Cref{eq:mmdsum} gives the parity characters $\chi_{\bm{a}}(\bm{x})=(-1)^{\bm{a}\cdot\bm{x}}$ indexed by $\bm{a}\in G$. For two bit strings $\bm{x},\bm{y}\in G$, $\|\bm{x}-\bm{y}\|_2^2$ equals the Hamming weight $|\bm{z}|$ of $\bm{z}=\bm{x}\oplus\bm{y}$.

To obtain the probability distribution we note that in Ref.~\cite{recio-armengol_train_2025} the authors used the Gaussian kernel with real-space bandwidth $\sigma$:
\begin{equation}
  \kappa_\sigma(\bm{z})=e^{-|\bm{z}|/(2\sigma^2)}.
\end{equation}
Its Fourier coefficients factor over the bits as
\begin{equation}
  \begin{aligned}
    \hat{\kappa}_\sigma(\bm{a}) &=2^{-M}\sum_{\bm{z}\in G}e^{-|\bm{z}|/(2\sigma^2)}(-1)^{\bm{a}\cdot\bm{z}} \\
    &=\prod_{j=1}^{M}\frac{1+(-1)^{a_j}e^{-1/(2\sigma^2)}}{2} \\
    &=(1-p_\sigma)^{M-|\bm{a}|}p_\sigma^{|\bm{a}|},
  \end{aligned}
\end{equation}
where $p_\sigma=(1-e^{-1/(2\sigma^2)})/2$. Thus, sampling a frequency $\bm{a}$ amounts to including each qubit independently with probability $p_\sigma$.

For a distribution $P_{\bm{\theta}}$ on $G$ coming from a quantum circuit, we note that $\mathbb{E}_{\bm{x}\sim P_{\bm{\theta}}}[\chi_{\bm{a}}(\bm{x})]=\mathbb{E}_{\bm{x}\sim P_{\bm{\theta}}}[(-1)^{\bm{a}\cdot\bm{x}}]$ corresponds to the expectation value of a Pauli-$Z$ string: $Z_{\bm{a}}=\bigotimes_{j=1}^{M}Z^{a_j}$, whose eigenvalues are $\chi_{\bm{a}}(\bm{x})$ on $\ket{\bm{x}}$. So the expectation value of the characters for a state $\rho_{\bm{\theta}}$ with measurement distribution $P_{\bm{\theta}}$ is $\langle Z_{\bm{a}}\rangle_{P_{\bm{\theta}}}=\operatorname{Tr}[\rho_{\bm{\theta}}Z_{\bm{a}}]$.
Substituting into \Cref{eq:mmdsum} gives the binary loss in Proposition~2 of Ref.~\cite{recio-armengol_train_2025},
\begin{equation}
  \operatorname{MMD}_{k_\sigma}^{2}(P_{\bm{\theta}},Q) =\mathbb{E}_{\bm{a}\sim\hat{\kappa}_\sigma} \!\left[\left(\langle Z_{\bm{a}}\rangle_{P_{\bm{\theta}}}-\langle Z_{\bm{a}}\rangle_Q\right)^2\right].
\end{equation}

\section{Phase-shifter expectation values of Gaussian states}\label{app:10}

\gbsev*
\begin{proof}
  Let $P$ denote the photon-number distribution of $\rho$, and define the generating function
  \begin{equation}
    G(\bm{z}) \coloneqq \sum_{\bm{n}\in\mathbb{N}_0^M} P(\bm{n}) \prod_{j=1}^{M}z_j^{n_j}, \qquad \max_j |z_j| \leq 1.
  \end{equation}
  Since $\lvert P(\bm{n})\prod_j z_j^{n_j}\rvert\leq P(\bm{n})$ on this closed polydisk and $\sum_{\bm{n}}P(\bm{n})=1$, the Weierstrass $M$-test implies that the series converges uniformly there. Hence $G$ is continuous on the closed polydisk, and
  \begin{equation}
    \operatorname{Tr}\!\left[\rho R(\bm{\omega})\right] = G\!\left(e^{i\omega_1},\ldots,e^{i\omega_M}\right).
  \end{equation}
  We first compute $G(\bm{z})$ for $|z_j|<1$. Define $Z(\bm{z}) \coloneqq \bigotimes_{j=1}^{M}z_j^{\hat n_j}.$ Then $Z(\bm{z})$ is trace class and $G(\bm{z}) = \operatorname{Tr}\!\left[\rho Z(\bm{z})\right].$ Let $D(\bm{\alpha}) \coloneqq \bigotimes_{j=1}^M \exp(\alpha_j\hat a_j^\dagger-\overline{\alpha_j}\hat a_j)$ and $\chi_A(\bm{\alpha})\coloneqq\operatorname{Tr}[A D(\bm{\alpha})]$. Completeness of the displacement operators gives
  \begin{equation}
    G(\bm{z}) = \frac{1}{\pi^M} \int_{\mathbb{C}^M} \chi_\rho(\bm{\alpha}) \chi_{Z(\bm{z})}(-\bm{\alpha}) \,\mathrm{d}^{2M}\bm{\alpha}.
  \end{equation}
  Following Cahill and Glauber~\cite{cahill_ordered_1969}, the diagonal matrix elements of the single-mode displacement operator are
  \begin{equation}
    \langle n|D(\alpha)|n\rangle = e^{-|\alpha|^2/2}L_n(|\alpha|^2).
  \end{equation}
  Combining this identity with the Laguerre generating function~\cite[Eq.~(4.17.3)]{lebedev_special_1972},
  \begin{equation}
    \sum_{n=0}^{\infty}z^nL_n(x) = \frac{1}{1-z}\exp\!\left(-\frac{xz}{1-z}\right), \qquad |z|<1,
  \end{equation}
  gives
  \begin{equation}
    \begin{aligned}
      \operatorname{Tr}\!\left[z^{\hat n}D(\alpha)\right] &= e^{-|\alpha|^2/2}\sum_{n=0}^{\infty}z^nL_n(|\alpha|^2) \\
      &= \frac{1}{1-z}\exp\!\left(-\frac{|\alpha|^2}{2}\frac{1+z}{1-z}\right), \quad |z|<1.
    \end{aligned}
  \end{equation}
  Define $E(\bm{z}) \coloneqq \operatorname{diag}\left(z_1,\ldots,z_M\right)^{\oplus 2}$ and $\Lambda(\bm{z}) \coloneqq \left(\mathbbm{1}+E(\bm{z})\right)\left(\mathbbm{1}-E(\bm{z})\right)^{-1}.$ Also introduce the doubled complex vectors and the change-of-basis matrix
  \begin{equation}
    \Breve{\bm{\alpha}} \coloneqq \begin{bmatrix}\bm{\alpha}\\\overline{\bm{\alpha}}\end{bmatrix}, \qquad W \coloneqq \frac{1}{\sqrt{2}}\begin{bmatrix}\mathbbm{1} & i\mathbbm{1}\\ \mathbbm{1} & -i\mathbbm{1}\end{bmatrix}, \qquad K \coloneqq \begin{bmatrix}\mathbbm{1} & 0\\ 0 & -\mathbbm{1}\end{bmatrix}.
  \end{equation}
  Thus, if $\bm{\mu}$ and $\Sigma$ are the real quadrature moments from \Cref{eq:gaussian_first_second_moments}, their doubled complex representations are
  \begin{equation}
    \Breve{\bm{\mu}}=W\bm{\mu}, \qquad \Sigma_{\mathrm c}=W\Sigma W^\dagger.
  \end{equation}
  The multimode characteristic function of $Z(\bm{z})$ is
  \begin{equation}
    \chi_{Z(\bm{z})}(\bm{\alpha}) = \frac{1}{\sqrt{\det(\mathbbm{1}- E(\bm{z}))}} \exp\!\left(-\frac{1}{4}\Breve{\bm{\alpha}}^\dagger \Lambda(\bm{z})\Breve{\bm{\alpha}}\right).
  \end{equation}
  Here and below, determinant square roots denote the analytic branches that are positive at $\bm{z}=\bm{0}$. The characteristic function of $\rho$ is
  \begin{equation}
    \chi_\rho(\bm{\alpha}) = \exp\!\left(-\frac{1}{4}\Breve{\bm{\alpha}}^\dagger K\Sigma_{\mathrm c}K\Breve{\bm{\alpha}} - \Breve{\bm{\alpha}}^\dagger K\Breve{\bm{\mu}}\right).
  \end{equation}
  Substitution into the trace formula and evaluation of the Gaussian integral yield
  \begin{equation}
    \begin{aligned}
      G(\bm{z}) &= \frac{2^M}{\sqrt{\det(\mathbbm{1}- E(\bm{z}))\det\!\left(\Sigma_{\mathrm c}+\Lambda(\bm{z})\right)}} \\
      &\quad {}\times\exp\!\left(-\Breve{\bm{\mu}}^\dagger \left(\Sigma_{\mathrm c}+\Lambda(\bm{z})\right)^{-1}\Breve{\bm{\mu}}\right).
    \end{aligned}
  \end{equation}
  For $|z_j|<1$, the Hermitian part of $\Lambda(\bm{z})$ is positive definite because
  \begin{equation}
    \operatorname{Re}\!\left(\frac{1+z_j}{1-z_j}\right) = \frac{1-|z_j|^2}{|1-z_j|^2}>0.
  \end{equation}
  Since $\Sigma_{\mathrm c}$ is positive definite, $\Sigma_{\mathrm c}+\Lambda(\bm{z})$ is therefore invertible on the open polydisk. Define $B_{\mathrm c}(\bm{z}) \coloneqq \left(\mathbbm{1}-E(\bm{z})\right)\Sigma_{\mathrm c} + \mathbbm{1} + E(\bm{z}).$ Since $\Sigma_{\mathrm c}+\Lambda(\bm{z}) = \left(\mathbbm{1}-E(\bm{z})\right)^{-1} B_{\mathrm c}(\bm{z})$, $B_{\mathrm c}(\bm{z})$ is invertible on the open polydisk. Since that domain is simply connected, its nonzero determinant has a unique analytic square root fixed by the stated value at $\bm{z}=\bm{0}$. We then have $\left(\Sigma_{\mathrm c}+\Lambda(\bm{z})\right)^{-1} = B_{\mathrm c}(\bm{z})^{-1}\left(\mathbbm{1}-E(\bm{z})\right)$, which yields
  \begin{equation}
    G(\bm{z}) = \frac{2^M}{\sqrt{\det B_{\mathrm c}(\bm{z})}} \exp\!\left(-\Breve{\bm{\mu}}^\dagger B_{\mathrm c}(\bm{z})^{-1}\left(\mathbbm{1}-E(\bm{z})\right)\Breve{\bm{\mu}}\right).
  \end{equation}
  The matrix $W$ is unitary and commutes with $E(\bm{z})$. Therefore, if
  \begin{equation}
    B(\bm{z}) \coloneqq (\mathbbm{1}-E(\bm{z}))\Sigma +\mathbbm{1}+E(\bm{z}),
  \end{equation}
  then $B_{\mathrm c}(\bm{z})=WB(\bm{z})W^\dagger$, and hence
  \begin{align}
    \det B_{\mathrm c}(\bm{z})&=\det B(\bm{z}),\\
    \Breve{\bm{\mu}}^\dagger B_{\mathrm c}(\bm{z})^{-1}(\mathbbm{1}-E(\bm{z}))\Breve{\bm{\mu}} &= \bm{\mu}^T B(\bm{z})^{-1}(\mathbbm{1}-E(\bm{z}))\bm{\mu}.
  \end{align}
  Consequently,
  \begin{equation}
    G(\bm{z}) = \frac{2^M}{\sqrt{\det B(\bm{z})}} \exp\!\left(-\bm{\mu}^T B(\bm{z})^{-1}(\mathbbm{1}-E(\bm{z}))\bm{\mu}\right).
  \end{equation}
  Writing $\Sigma(\bm{z})=B(\bm{z})/2$ now gives
  \begin{equation}
    G(\bm{z}) = \frac{1}{\sqrt{\det\Sigma(\bm{z})}} \exp\!\left(-\frac{1}{2}\bm{\mu}^T\Sigma(\bm{z})^{-1}(\mathbbm{1}-E(\bm{z}))\bm{\mu}\right).
  \end{equation}
  The matrix $B$ remains invertible on the distinguished boundary of the polydisk: if no $z_j$ equals one, the Hermitian part of $\Sigma_{\mathrm c}+\Lambda(\bm{z})$ is $\Sigma_{\mathrm c}>0$; if some $z_j$ equals one, reordering the corresponding quadratures produces a block-triangular matrix with a $2\mathbbm{1}$ block and reduces the same argument to the other modes. Taking the boundary values $z_j=e^{i\omega_j}$ therefore gives
  \begin{equation}
    \operatorname{Tr}\!\left[\rho R(\bm{\omega})\right] = \frac{\exp\!\left(-\frac{1}{2}\bm{\mu}^T\Sigma(\bm{\omega})^{-1}\left(\mathbbm{1}-E(\bm{\omega})\right)\bm{\mu}\right)}{\sqrt{\det \Sigma(\bm{\omega})}}.
  \end{equation}
\end{proof}
\AddToHook{env/thebibliography/begin}{\colorlet{red}{black}\renewcommand{\selectlanguage}[1]{}}
\bibliography{references}

\end{document}